\documentclass[onecolumn,floatfix,preprintnumbers,a4paper,nofootinbib,superscriptaddress]{revtex4-2}
\usepackage[utf8]{inputenc}
\usepackage[T1]{fontenc}
\usepackage{amsmath,amssymb}
\usepackage{amsfonts}
\usepackage{bm}
\usepackage{courier}
\usepackage{graphics}
\usepackage{graphicx}
\usepackage{braket}
\usepackage{comment}
\usepackage{float}
\usepackage{amsmath}
\usepackage{amssymb}
\usepackage[normalem]{ulem}
\usepackage[mathscr]{euscript}
\usepackage{acronym}
\usepackage{float}
\usepackage[caption=false]{subfig}
\usepackage{multirow}
\usepackage{graphicx}
\usepackage{multirow}
\usepackage{graphicx}
\usepackage[usenames,dvipsnames,table,xcdraw]{xcolor}
\definecolor{linkcolor}{rgb}{0.6, 0, 0.5} 
\usepackage[unicode, colorlinks=true, linkcolor=linkcolor, citecolor=linkcolor, filecolor=linkcolor, urlcolor=linkcolor, linktocpage, breaklinks]{hyperref}
\usepackage[nameinlink,capitalise]{cleveref}
\usepackage{tensor}
\usepackage{verbatim}
\usepackage{wrapfig}
\usepackage{soul}

\makeatletter
\renewcommand{\l@subsubsection}[2]
\makeatother

\makeatletter
\newcommand{\appendixnotoc}{%
  \appendix
  \let\addcontentsline\@gobblethree
}
\makeatother

\def\d{\textrm{d}}

\graphicspath{{fig}}

\newcommand{\sapienza}{Dipartimento di Fisica, Sapienza Università 
	di Roma, Piazzale Aldo Moro 5, 00185, Roma, Italy}
\newcommand{\infn}{INFN, Sezione di Roma, Piazzale Aldo Moro 2, 00185, Roma, Italy}

\newcommand{\PI}{Perimeter Institute for Theoretical Physics, 31 Caroline St N, Waterloo, ON N2L 2Y5, Canada}
\begin{document}

\author{Romeo Felice Rosato}
\email{romeofelice.rosato@uniroma1.it}
\affiliation{\sapienza}
\affiliation{\infn}

\author{Marina De Amicis}
\email{mdeamicis@perimeterinstitute.ca}
\affiliation{\PI}

\title{Prompt response in Schwarzschild II: full small frequency regime}

\begin{abstract}
We compute the small-frequency contribution to the time-domain prompt response of a Schwarzschild background, defined as the Green's function component that reaches an observer at null infinity first.
We provide a closed form for this signal, in terms of the observer retarded time and the source location, valid for generic values of the latter.
Previous literature computed only one contribution to the prompt, written as a polynomial in the retarded time, coming from a pole at $\omega=0$ in the spectral plane.
We identify two new contributions.
A finite superposition of powers of logarithms with polynomial prefactors functions of the observer retarded-time, originating from a singular branch point in $\omega=0$.
An infinite combination of powers of logarithms with inverse-power prefactors in the retarded time, approximating the small frequency component of a branch cut running over the whole positive imaginary axis.
We test our predictions against numerical experiments. For sources located at intermediate and large distances,
$r\gtrsim 50M$, our prediction accurately reproduces the numerical prompt response.
For sources close to the black hole, our model loses accuracy towards the ringdown starting time; it is only valid in an initial time window which shrinks as the source grows closer to the black hole.
This mismatch at closer distances follows from neglecting intermediate and high frequency contributions, while our model provides a full and accurate description of the small frequency sector.
\end{abstract}

\maketitle


\twocolumngrid
\tableofcontents
\onecolumngrid

\section{Introduction}

Current gravitational-wave (GW) observations~\cite{LIGOScientific:2016aoc,LIGOScientific:2014pky,VIRGO:2014yos,KAGRA:2020tym,KAGRA:2021vkt,LIGOScientific:2025slb,LIGOScientific:2026wfs} have opened a window into the strong-field, dynamical regime of gravity. With improving detector sensitivities and planning of next-generation detectors~\cite{Saleem:2021iwi,Pandey:2024mlo,LISA:2024hlh,ET:2025xjr}, it will be possible to test General Relativity with unprecedented precision~\cite{Berti:2015itd,LIGOScientific:2021sio,LIGOScientific:2025rsn,LIGOScientific:2025rid,LIGOScientific:2025brd}.
To this end, it is necessary to have accurate models predicting  the different signals that we observe/expect to detect.

In the context of binary black hole mergers, numerical relativity (NR) already provides accurate models valid throughout the full evolution of the system~\cite{Pretorius:2005gq}: during the inspiral, while two distinct black holes (BHs) orbit around each other; in the merger, a highly dynamical regime during which a common horizon between the BHs is formed; in the ringdown, the final stage of the evolution, during which the dynamical BH product of the merger relaxes towards a stationary equilibrium configuration.
Numerical templates must be complemented with analytical ones. Such closed form predictions can be obtained during the inspiral by first principles (i.e., by solving Einstein's equations under some approximation scheme), through the Effective One body (EOB) approach~\cite{Buonanno:1998gg,Damour:2009zoi} for generic mass ratios, and through the self-force approach~\cite{Pound:2021qin} for intermediate and extreme mass ratios. 
During the merger and in the \textit{early} ringdown, the spacetime is too dynamical and the only closed form models available are purely phenomenological~\cite{Baker:2008mj,Damour:2014yha}.
Sometime after the peak of luminosity is emitted (typically identified as the merger time), in particular~\cite{London:2014cma,London:2018gaq,Baibhav:2023clw,Mitman:2025hgy} $\gtrsim 10M-20M$, it is possible once again to obtain first principle predictions, valid for generic mass ratios.
This was made possible by leveraging BH perturbation theory~\cite{Chandrasekhar:1975zza,Leaver:1985ax,Leaver:1986gd,Andersson:1996cm,Berti:2009kk} (see also the comprehensive review~\cite{Berti:2025hly}): the spacetime is approximated by some perturbations on top of the remnant equilibrium geometry. These perturbations can then be evolved by means of the Green's function. 

In this context, Leaver~\cite{Leaver:1985ax,Leaver:1986gd} introduced a useful decomposition of the Green's function into three different contributions: a \textit{prompt response} carrying the initial radiation that reaches the observer; an intermediate ringing, characterized by an infinite superposition of exponentially damped sinusoids, the quasinormal frequencies (QNFs); the tail~\cite{Price:1971fb,Price:1972pw}, a superposition of inverse power-law decays that reach the observer last.
Leaver~\cite{Leaver:1985ax,Leaver:1986gd} identified the spectral origin of the QNFs as poles of the propagator in the lower half of the complex frequency plane, and he linked the tail to a branch cut on the negative imaginary axis.
The QNFs were later found in NR simulations of comparable-mass binary mergers, in the post-merger phase (denoted, for this reason, ringdown)~\cite{Berti:2025hly}, and they are routinely measured in real gravitational wave data\cite{LIGOScientific:2016lio,LIGOScientific:2020tif,LIGOScientific:2021sio,LIGOScientific:2025rid,LIGOScientific:2025wao,Berti:2025hly,LIGOScientific:2026wpt,LIGOScientific:2026oim}.
Moreover, tails were recently identified in comparable masses simulations~\cite{DeAmicis:2024eoy,Ma:2024hzq}.
Recent developments on the Green's function modelling side~\cite{Chavda:2024awq,DeAmicis:2025xuh,DeAmicis:2026wqd,Arnaudo:2026tcy}, allowed to find a complete inspiral-merger-description for the signal propagated by the quasinormal modes (QNMs) in the extreme mass ratio limit~\cite{DeAmicis:2025xuh,DeAmicis:2026wqd}, and to predict when the stationary ringdown would start, again in the particle limit~\cite{Kuntz:2026crc}. 
In parallel, new descriptions of the ringdown in frequency domain based on the remnant's greybody factors are emerging~\cite{Oshita:2023cjz,Rosato:2024arw,Okabayashi:2024qbz,Rosato:2025ulx,Rosato:2026moe,Rosato:2026apq,Rosato:2026tsr}.

Unlike QNMs and tails, the prompt response has been overlooked in the past, until recent developments. 
Current literature is at the stage of searching for a closed-form prediction for the prompt propagator, a necessary first step before searching for a new type of signal associated with it in binary mergers. 
Among the past work we mention that of Leaver~\cite{Leaver:1986gd}, which identified the spectral origin of the prompt with high frequency arcs in the complex frequency plane, a view that has been recently challenged. 
Recent results are built on a result by Andersson~\cite{Andersson:1996cm}, that introduced a split of the Green's function into two different contributions: a term which travels directly to the observer generating the prompt (usually denoted as $\tilde{G}^{(1)}$ or $\tilde{G}^{(-)}$), and a term that carries the QNMs (usually denoted as $\tilde{G}^{(2)}$ or $\tilde{G}^{(+)}$).
In Refs.~\cite{Arnaudo:2025uos,Kuntz:2025gdq}, this split was leveraged to investigate the prompt response for the Schwarzschild-de Sitter and the Pöschl-Teller backgrounds; these works associated the prompt with \textit{Matsubara poles} along the whole (positive only) imaginary axis for $\tilde{G}^{(1)}$ ($\tilde{G}^{(2)}$).
Refs.~\cite{DeAmicis:2026tus,Su:2026fvj,Ma:2026qbq} were the first to study the Schwarzschild case. 
In particular, Ref.~\cite{DeAmicis:2026tus} identified as spectral contribution to the prompt a pole of $\tilde{G}^{(1)/(-)}$ at the origin of the complex plane, and computed the associated time-domain contribution to the prompt in a post-Minkowskian approximation.
Refs.~\cite{Su:2026fvj,Ma:2026qbq}, studied the whole prompt numerically, confirming the presence of this pole, and finding a new contribution to the prompt, associated to a branch cut of $\tilde{G}^{(2)/(+)}$ along the imaginary axis.
This work is a direct extension of Ref.~\cite{DeAmicis:2026tus}: we find a closed form expression of all the small-frequency contributions to the prompt response valid for generic locations of the source. We integrate them to obtain the respective analytical expressions as functions of the observer's retarded time.


\section{Summary}
In this work, we derive a closed form expression for the low-frequency prompt response in a Schwarzschild background. 
The framework is set in Sec.~\ref{sec:framework}, where we introduce the Regge-Wheeler equation and the splitting of the Green's function into two causal components ($\tilde{G}^{(1)}$ and $\tilde{G}^{(2)}$), along with the conventions used in this paper.
We give a brief recap of the relevant spectral features in Sec.~\ref{sec:spec_struct}, in particular: a meromorphic pole at $\omega=0$ in both components $\tilde{G}^{(1),(2)}$~\cite{DeAmicis:2026tus}; a singular branch point at $\omega=0$ in $\tilde{G}^{(1),(2)}$; an integrable branch-cut along the positive imaginary axis in $\tilde{G}^{(2)}$~\cite{Su:2026fvj}. 
We then compute the solutions of the RW equation in the small frequency limit. 
To obtain them, we start by imposing an ansatz on the solutions, which factors out their (fixed) plane-wave behavior at spatial infinity.
We then expand in small $\omega$ directly the RW equation, so obtaining a recursive set of equations, with the same structure at each order.
This approach allows us to obtain solutions in the $|\omega|\ll1$ limit, for generic location $r$ of the source.
To fix the correct normalization at spatial infinity, once the solutions are found, we match them with the Mano-Suzuki-Takasugi (MST) ones, in the overlap region defined by $1\ll \bar{r}\ll |\bar\omega|^{-1}$.
Details on features of the MST solutions are summarized in Apps.~\ref{app:MST_coefficients},~\ref{app:Kummer_decomposition},~\ref{app:MST_amplitudes} and~\ref{app:MST_higher_orders}, while the explicit expression of the connection coefficients is reported in Apps.~\ref{app:higher_order_matching} and~\ref{app:GF_higher_coefficients}.
We then proceed in Sec.~\ref{sec:time_domain} to integrate the relevant spectral features, to pass to the time domain.
In Subsec.~\ref{subsec:time_poles}, we integrate the meromorphic pole in $\omega=0$, which yields a polynomial of order $\ell$ (multipole number) in the observer retarded time. For $\ell=2$ in the odd sector, this translates to
\begin{align}
G^{\rm pole}_{\ell=2 \,m,\rm odd}(\bar{u}-\bar{u}';\bar{r}_*')=&\Theta\left(\bar{u}-\bar{u}'\right)\Theta\left(\bar{u}'+2\bar r_*'-\bar{u}\right)\times\notag\\
&\left[-\frac{15}{4}Q(\bar r')\left(\bar{u}-\bar{u}'-\bar{r}_*'-c_E\right)^2+\left(\frac{107}{28}c_E-\frac{498157}{23520}+\frac{5\pi^2}{8}\right)Q(\bar r')+\frac{15}{2}W(\bar r')\right]\,,
\end{align} 
where $\bar{u}=\bar{t}-\bar{r}_*$, with $(\bar{t},\bar{r}_*)$ the observer location in $M=1/2$ units, primed quantities $(\cdot)'$ refer to the source, and explicit expressions for $Q(\bar{r}),\,W(\bar{r})$ can be found in Sec.~\ref{sec:small_freq} Eq.~\eqref{eq:L0_PQ} and App.~\ref{app:higherorders} Eq.~\eqref{eq:W_def}, respectively.
This result is consistent with Ref.~\cite{DeAmicis:2026tus}, but it is exact, in the sense that it doesn't imply a large $r$ approximation. However, we show in Sec.~\ref{subsec:PM_comparison}, that the post-Minkowskian approximation converges to the generic $r$ solution even at intermediate distance of the source from the black hole.

In Subsec.~\ref{subsec:time_sbp}, we integrate the singular branch point in $\omega=0$; focusing again on $\ell=2$, we found the following behavior in the retarded time 
\begin{align}
G^{\rm sbp}_{\ell=2 \,m,\rm odd}(\bar{u}-\bar{u}';\bar{r}_*')=&\Theta\left(\bar{u}-\bar{u}'\right)\Theta\left(\bar{u}'+2\bar r_*'-\bar{u}\right)Q(\bar r')\times
\notag\\
&
\bigg\lbrace
-\frac{15}{4}[\log(\bar{u}'+2\bar r_*'-\bar{u})]^2
-\frac{1}{28}\log(\bar{u}'+2\bar r_*'-\bar{u})\, \left[457+210(\bar{u}-\bar{u}'-\bar{r}_*'-\log2)\right]
\notag\\
&
+\frac{5\pi^2}{8}
+\frac{\gamma_E}{28}(-457 + 105 \gamma_E + 105 \log4 - 210 \bar{r}_*')
-
\frac{15}{2}(\gamma_E-1)
(\bar{u}-\bar{u}'-2\bar{r}_*')
\bigg\rbrace
\end{align}
This is a novel contribution to the prompt, that was not identified before in any other work and again, it is an exact result valid for all source locations $r'$.

Lastly, in Subsec.~\ref{subsec:time_bc}, we solve the contribution of the locally integrable branch cut along the positive imaginary axis, which characterizes $\tilde{G}^{(2)}$, the component of the Green's function which contains the quasinormal modes.
While the results for the meromorphic pole and the singular branch point in $\omega=0$ are exact, we can only provide an approximated result for the branch cut integral, which focuses on the small-$\omega$ expansion and completely neglects the intermediate and high frequency.
As a result, if the meromorphic pole and singular branch point in $\omega=0$ contributions to the time domain are composed by a finite number of terms, the branch point contributions will be a superposition of an infinite number of terms.
Since we truncate the branch-cut contribution to the $\bar\omega$-domain Green's function at order $\mathcal{O}(\bar\omega^3\log\bar\omega^6)$, we obtain the following approximation for the time-domain branch-cut signal 
\begin{equation}
\begin{split}
G^{(2),\,\rm bc}(\bar{u}-\bar{u}';\bar{r}_*')=&-\Theta\left(\bar{u}-\bar{u}'\right)\Theta\left(\bar{u}'+2\bar r_*'-\bar{u}\right)\times \left[\sum_{k=1}^{3}c_{0k}^{(-)}(\bar r)\,\mathcal I_{0,k}(\bar u-\bar u' -2\bar{r}_*')-\right.\\
&\left.\sum_{k=1}^{4}c_{1k}^{(-)}(\bar r')\,\mathcal I_{1,k}(\bar u-\bar u' -2\bar{r}_*')\sum_{k=1}^{5}c_{2k}^{(-)}(\bar r')\,\mathcal I_{2,k}(\bar u-\bar u' -2\bar{r}_*')+\mathcal O\!\left(\frac{\log^5(2\bar{r}_*'+\bar u'-\bar u)}{(2\bar{r}_*'+\bar u'-\bar u)^4}\right)\right]\,,
\end{split}
\end{equation}
where
\begin{equation}
\mathcal I_{n,k}(\bar u-\bar{u}'-2\bar{r}_*') = \frac{1}{(2\bar{r}_*'+\bar u'-\bar u)^{n+1}} \sum_{i=0}^{k-1} I_i \log(2\bar{r}_*'+\bar u'-\bar u)^i\,.
\end{equation}

\begin{figure*}[t]
\centering
\includegraphics[width=0.7\textwidth]{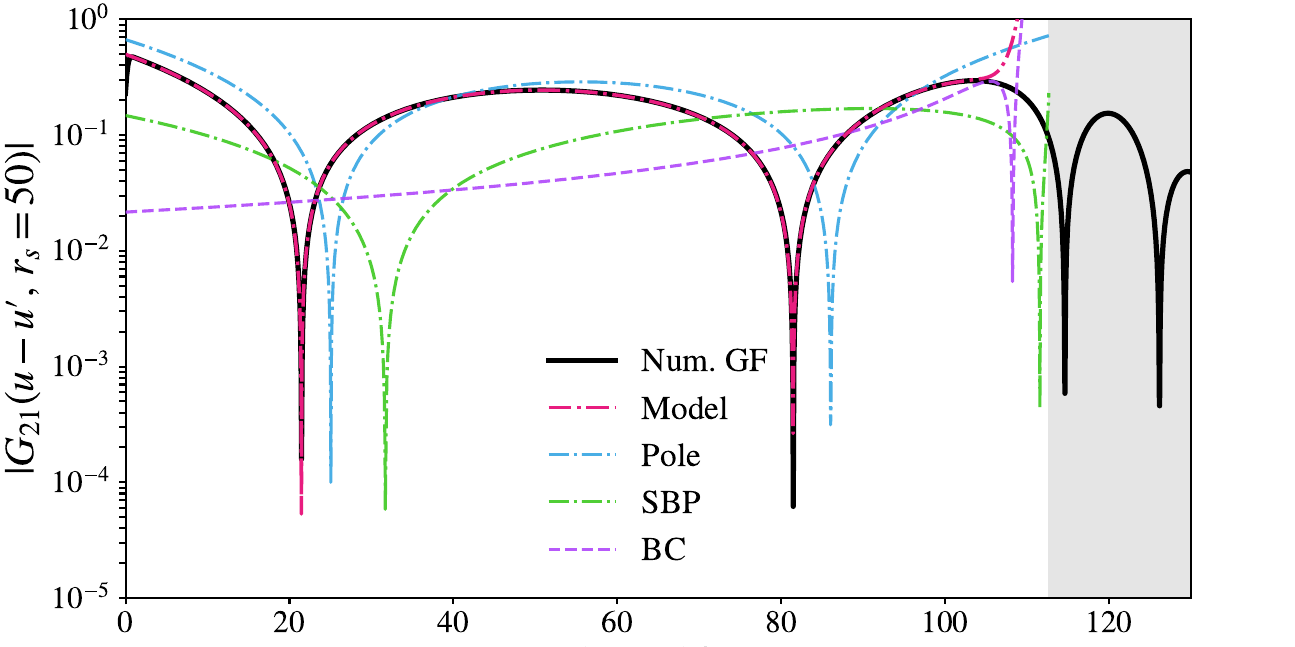}
\caption{Absolute value of the $(\ell,m)=(2,1)$ Green's function for a source located at $r'=50M$, vs the observer retarded time $u=t-r_*$ shifted by the retarded time at the source $u'=t'-r_*'$. The dash-dotted purple curve denotes our model prediction for the prompt, compared against the full numerical Green's function (thick black). The remaining curves show different contributions to the prompt: the pole (dot-dashed, light blue), the singular branch point (SBP, dot-dashed, green), the locally integrable branch-cut (BC, dotted, lilac). The white region corresponds to the prompt interval $0<u-u'<2r_*(r')$, while the shaded region lies outside this interval.}
\label{fig:summary_plot}
\end{figure*}

In Section~\ref{sec:results}, we provide a detailed analysis of each of the three contributions to the prompt discussed above. We discuss which one is more relevant depending on the source location, and how they evolve in the time window during which the prompt is active. We compare our prediction against numerical simulations of the Green's function, to find that our model works well for large and intermediate distances $r'$ of the source, $r'\gtrsim 50M$. At smaller $r'$, intermediate and high-frequency sectors of the branch cut are relevant: neglecting them yields a visible mismatch against the numerical values, more accentuated for later times, close to when the ringdown starts.
Here, in Fig.~\ref{fig:summary_plot}, we show an example of our comparison for a source located at $r'\gtrsim 50M$. From this figure, it is possible to see the morphology of each contribution to the prompt; while none of them yields the numerical value alone, once summed the predicted prompt is overall accurate, and loses precision only close to the ringdown starting time.
\section{Framework}
\label{sec:framework}
In this work, we analyze the Green's function of the Schwarzschild background, described by the metric
\begin{equation}
    ds^2=-f(r)\,dt^2+\frac{dr^2}{f(r)}+r^2d\Omega^2\,,\qquad f(r)=1-\frac{2M}{r}\,.
    \label{eq:metric}
\end{equation}
We consider small perturbations on top of this geometry, and analyze them at linear level through the Regge-Wheeler/Zerilli formalism~\cite{Regge:1957td,Zerilli:1970se}.
The Green's function of the problem is defined as follows
\begin{equation}
    \left[\partial_t^2-\partial_{r_*}^2+V^{\rm RW,Z}(r)\right]G(t-t';r_*,r_*')=\delta(t-t')\,\delta(r_*-r_*') \,,
    \label{eq:GF_definition}
\end{equation}
where we introduced the tortoise coordinate $r_*=r+2M\log\left(r/(2M)-1\right)$.
In the above, $V^{\rm RW,Z}(r)$ indicates the potential barrier expression for the even (Zerilli) or odd (Regge-Wheeler) sector. Since in the current work we will focus on the odd sector, we give below the explicit expression of $V^{\rm RW}(r)$, and refer to Ref.~\cite{Zerilli:1970se} for the expression of $V^{\rm Z}(r)$ 
\begin{equation}
    V^{\rm RW}(r)=f(r)\left[\frac{\ell(\ell+1)}{r^2}-\frac{6M}{r^3}\right]\,.
    \label{eq:V_RW}
\end{equation}
In this paper, we provide analytical expressions of all low frequency contributions to the prompt response. Therefore, we will start our analysis from the frequency domain, with the Fourier transformed Green's function satisfying the criterion.
\begin{equation}
    \left[\frac{d^2}{dr_*^2}+\omega^2-V^{\rm RW}(r)\right]\tilde G(\omega;r_*,r_*')=-\delta(r_*-r_*')\,.
    \label{eq:GF_frequency}
\end{equation}
We will then perform an analytical continuation to the complex $\omega$ plane and study $\tilde{G}(\omega;r_*,r_*')$ spectral features. Finally we will move to the time domain through the antitransform
\begin{equation}
    G(t-t';r_*,r_*')=\frac{1}{2\pi}\int_{-\infty+i\epsilon}^{+\infty+i\epsilon}d\omega\,e^{-i\omega(t-t')}\,\tilde G(\omega;r_*,r_*')\,.
    \label{eq:inverse_Fourier}
\end{equation}

Let $r_*$and $r_*'$ be the location of the observer and of the compact source, respectively. We always assume $r_*>r_*'$ and $r_*\gg1$, so that the $\omega$-transformed Green's function is
\begin{equation}
    \tilde G(\omega;r_*,r_*')=\frac{i \,e^{i\omega r_*}}{2\omega A_{\rm in}(\omega)}u^{\rm in}(\omega,r')\,,
    \label{eq:GF_Wronskian}
\end{equation}
where the \textit{in}-mode is defined through its boundary condition at the horizon, fixed to $u^{\rm in}(\omega,r')=e^{-i\omega r_*'},\,r_*'\rightarrow-\infty$. The coefficient $A_{\rm in}$ is instead defined through the asymptotic expression of $u^{\rm in}(\omega,r')$ at $r_*'\rightarrow\infty$
\begin{equation}
u^{\rm in}(\omega,r')\underset{r_*'\rightarrow\infty}{=}A_{\rm in}(\omega)\,e^{-i\omega r_*'}+A_{\rm out}(\omega)\,e^{i\omega r_*'}\, .
\label{eq:A_in_out_defs}
\end{equation}
In order to study the prompt response, it is useful to split the Green's function above into two components~\cite{Andersson:1996cm}
\begin{equation}
   \tilde G^{(1)}(\omega;r_*,r_*')= \frac{i e^{i \omega r_*}}{2\omega}\,u^{\rm down}(\omega,r')\,,\quad\quad \tilde{G}^{(2)}(\omega;r_*,r_*')= \frac{i e^{i \omega r_*} }{2\omega}\, \frac{A_{\rm out}(\omega)}{A_{\rm in}(\omega)} u^{\rm up}(\omega,r')\,,
    \label{eq:G12}
\end{equation}
with the \textit{up} and \textit{down} modes fixed by their boundary data at $r_*\rightarrow\infty$ as unitary outgoing and ingoing plane waves, respectively, in this limit.
Since the Regge-Wheeler potential is real, the $ u^{\rm down}(\omega,r)$ solution (or equivalently the $ u^{\rm up}(\omega,r)$ solution) is not constructed independently but is defined by
\begin{equation}
    u^{\rm down}(\omega,r) = \left(u^{\rm up}(\omega^*,r)\right)^*\,,
    \label{eq:down_from_up}
\end{equation}
where we use the notation $(\cdot)^*$ to denote complex conjugation.
For real frequencies, Eq.~\eqref{eq:down_from_up} reduces to the usual complex
conjugation relation between ingoing and outgoing waves.

The analytical predictions computed in this work for the prompt response will be compared with numerical Green's functions data; we refer to Sec.~II of Ref.~\cite{DeAmicis:2026tus} for details on how these numerical waveforms were obtained.

Throughout this work, we introduce the dimensionless variables
\begin{equation}
    \bar\omega= 2M\omega\,,
    \qquad
    z=\omega r\,,
    \qquad
    \bar r= \frac{r}{2M}\,, \qquad \bar r_*={r_* \over 2M}=\bar r+\log\left(\bar r -1\right)\,,\qquad \bar t={t \over 2M}\,.
    \label{eq:dimensionless_frequency}
\end{equation}
We adopt the standard convention for the branch of the logarithm, i.e. $\log(i\bar \omega)$ and $\log(-i\bar \omega)$ with branch cuts along the positive and negative imaginary axes respectively.
We will assume odd-parity perturbations and focus on the $\ell=2$ multipole. Our methods can be easily extended to the even sector, where an analytical model for the prompt can be obtained directly from our results leveraging Chandrasekhar's transformations~\cite{Chandrasekhar:1985kt}.

In the following, we introduce the shorter notation
\begin{equation}
  \tilde{\mathcal{G}}^{(1,2)}(\omega;r_*')=e^{-i \omega(r_*\mp r_*')}\tilde{G}^{(1,2)}(\omega;r_*,r_*')\,,
\end{equation}
with the plane wave phase (both at the observer and at the source) factored out.

\section{Spectral structure of the prompt response}
\label{sec:spec_struct}
In this section, we summarize the analytic structure of the Schwarzschild Green's function in the frequency domain, employing the Mano-Suzuki-Takasugi (MST) formalism~\cite{Mano:1996vt}.

\subsection{MST representation of the solution}\label{subsec:MST_solution}

It is useful to recast the MST solution~\cite{Mano:1996mf} in a form that makes its asymptotic plane wave behavior and its branch cut structure explicit. For example, for the outgoing $u^{\rm up}(\omega,r)$ solution one has 
\begin{equation}
    u^{\rm up}(\omega,r) =  \frac{e^{i\omega r_*}}{\mathcal{N}^{\rm up}(\omega)} {(\bar r-1)^{-2 i \bar \omega} \over \bar r ^{-i\bar\omega}}  (-2iz)^{\nu+1} \sum_{n=-\infty}^{+\infty}  a_n^{\nu}(\bar\omega)\, \frac{ \Gamma(n+\nu-1-i\bar\omega) \Gamma(n+\nu+1-i\bar\omega) }{    \Gamma(n+\nu+1+i\bar\omega)  \Gamma(n+\nu+3+i\bar\omega )  }(-2iz)^n\, \Psi_n^{\nu}(\bar\omega,z)\,,
    \label{eq:MST_up_manifest}
\end{equation}
where $\nu=\nu_\ell(\bar\omega)$ is the renormalized angular momentum and
$a_n^\nu(\bar\omega)$ are the usual MST expansion coefficients, both defined in Appendix~\ref{app:MST_coefficients}, while $\Psi_n^{\nu}(\bar\omega,z) =  U\!\left(n+\nu+1-i\bar\omega,   2n+2\nu+2,-2iz\right)$ is the Tricomi $U$ function. 
The normalization giving unit outgoing amplitude at infinity is
\begin{equation}
    \mathcal{N}^{\rm up}(\omega)   = (-2i\bar\omega)^{i\bar\omega} \sum_{n=-\infty}^{+\infty}a_n^{\nu}(\bar\omega)\,   \frac{ \Gamma(n+\nu-1-i\bar\omega) \Gamma(n+\nu+1-i\bar\omega) }{    \Gamma(n+\nu+1+i\bar\omega)  \Gamma(n+\nu+3+i\bar\omega )  }\,.   \label{eq:Nup_def}
\end{equation}
Only three terms in Eq.~\eqref{eq:MST_up_manifest} possess a branch cut. The first two are $(-2iz)^{\nu}$, appearing in the prefactor, and $(-2i\bar \omega)^{i\bar \omega}$ in the normalization. Both are expressible in terms of exponentials involving $\log(-i\bar \omega)$, that has a branch cut in the lower half complex plane. The third is the Tricomi $U$-function, that introduces the same branch cut as discussed in App.~\ref{app:Kummer_decomposition}.

It follows that the outgoing solution $u^{\rm up}(\omega,r)$ possesses a branch cut only on the negative imaginary axis. The structure of the ingoing solution follows directly from $u^{\rm down}(\omega,r)=(u^{\rm up}(\omega^*,r))^*$: under this transformation one has $\log(-i\bar\omega)^*=\log(i\bar\omega)$, hence $u^{\rm down}(\omega,r)$ has a branch cut on the positive imaginary axis.

\subsubsection{Scattering amplitudes and branch structure}

The solution $u^{\rm in}(\omega,r_*)$ (purely ingoing boundary condition at the horizon), can be written in terms of the $u^{\rm up,down}(\omega,r_*)$ modes as
\begin{equation}
    u^{\rm in}(\omega,r) = A_{\rm in}(\omega)\,u^{\rm down}(\omega,r) + A_{\rm out}(\omega)\,u^{\rm up}(\omega,r)\,,
    \label{eq:scattering_relation}
\end{equation}
The MST expressions~\cite{Mano:1996vt} for these amplitudes can be rearranged so that their branch structure is explicit. We define
\begin{equation}
    K_{\nu}  = \bar\omega^{-\nu-1} \mathcal K_{\nu}\, \qquad  K_{-\nu-1} =\bar\omega^{\nu} \mathcal K_{-\nu-1},
    \label{eq:Khat_definition}
\end{equation}
where $ \mathcal K_{\nu}$ and $\mathcal K_{-\nu-1}$ are single-valued functions in a neighbourhood of $\bar\omega=0$. Their complete expressions are given in Appendix~\ref{app:MST_amplitudes}.

The outgoing amplitude can then be written as
\begin{equation}
\begin{split}
    A_{\rm out}(\omega)   =&   \left(2^{-1+i\bar\omega}  \sum_{n=-\infty}^{+\infty}   a_n^\nu(\bar\omega)(-i)^n\right)   \bigg[     K_{\nu}(\bar\omega)(i\bar\omega)^{-\nu-1+i\bar\omega}    +     K_{-\nu-1}(\bar\omega)    (i\bar\omega)^{\nu+i\bar\omega}   \bigg]\,.    \label{eq:Aout_manifest}
\end{split}
\end{equation}
Similarly, the incoming amplitude reads
\begin{equation}
    A_{\rm in}(\omega) =  \left(2^{-1-i\bar\omega}  \sum_{n=-\infty}^{+\infty} a_n^\nu(\bar\omega)i^n \frac{\Gamma(n+\nu+1+i\bar\omega)}    {\Gamma(n+\nu+1-i\bar\omega)}\right)  \bigg[   K_{\nu}(\bar\omega)  (-i\bar\omega)^{-\nu-1-i\bar\omega}+ K_{-\nu-1}(\bar\omega)\frac{\sin[\pi(\nu+i\bar\omega)]}       {\sin[\pi(\nu-i\bar\omega)]}  (-i\bar\omega)^{\nu-i\bar\omega} \bigg]\,. \label{eq:Ain_manifest}
\end{equation}
Equations~\eqref{eq:Aout_manifest} and~\eqref{eq:Ain_manifest} follow from the standard MST amplitudes~\cite{Mano:1996vt},  after converting to the plane-wave normalization $u^{\rm up/down}(\omega,r_*)= e^{\pm i\omega r_*},\,r_*\rightarrow\infty$.
The prefactors and $ K_{\nu}$ and $ K_{-\nu-1}$ are single-valued near the origin. The branch structure is therefore entirely
carried by
\begin{equation}
    (i\bar\omega)^\alpha   =e^{\alpha \log(i\bar\omega)}, \qquad   (-i\bar\omega)^\alpha=e^{\alpha \log(-i\bar\omega)}\,.
\label{eq:amplitude_branch_factors}
\end{equation}
It follows that $A_{\rm out}$ has a branch cut along the positive imaginary axis, whereas $A_{\rm in}$ along the negative imaginary axis.
\subsection{Summary of the spectral structure}
\label{subsec:spectral_summary}
\begin{figure}[h]
\centering
\includegraphics[width=0.85\textwidth]{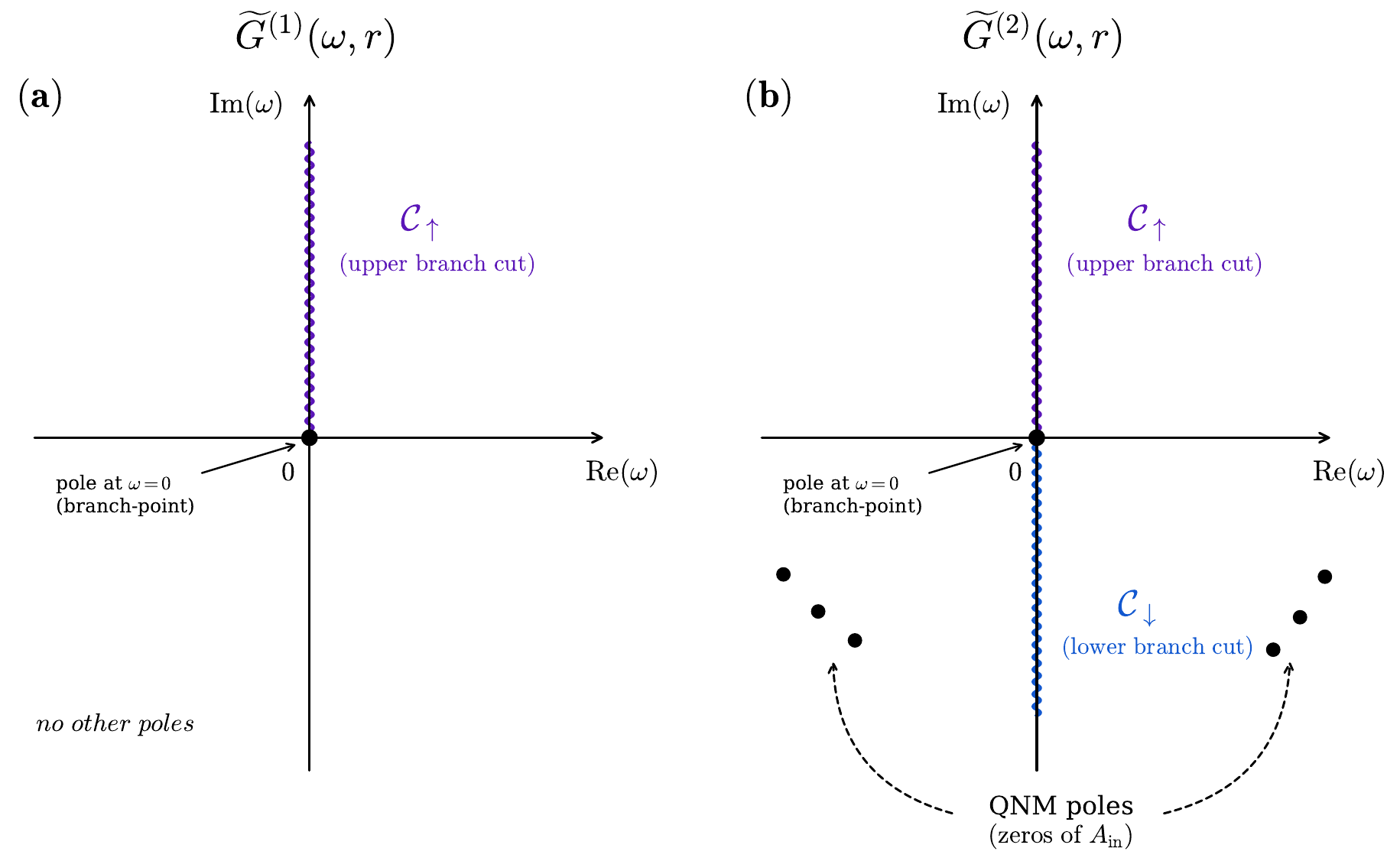}
\caption{
Schematic representation of the complex frequency spectral structure of the two Green's function contributions introduced in Eq.~\eqref{eq:G12}. The singularity at $\omega=0$ combines a pole with a branch point. The first contribution has only a branch cut along the positive imaginary axis, while the second also along the negative imaginary axis, together with the
quasinormal-mode poles in the lower half plane.
}
\label{fig:spectral_structure_kernels}
\end{figure}
Fig.~\ref{fig:spectral_structure_kernels} briefly summarizes the spectral structure relevant for the decomposition used in this work. The first Green's  function contribution, $\tilde{\mathcal{G}}^{(1)}(\omega;r_*,r_*')$, is proportional to the down solution. Since $u^{\rm down}(\omega,r)$ is the complex conjugate of $u^{\rm up}(\omega^*,r)$, its branch structure is the reflection of that of the \textit{up} solution across the real-frequency axis. Consequently, $\tilde{\mathcal{G}}^{(1)}$ has a branch point at $\omega=0$ and a branch cut along the positive imaginary axis (denoted by $\mathcal{C}_{\uparrow}$ in figure)~\cite{Su:2026fvj,Ma:2026qbq}. In addition, a meromorphic pole sector superposed on the branch point is present~\cite{DeAmicis:2026tus}. No other isolated poles occur away from $\omega=0$.

The second contribution, $\tilde{\mathcal{G}}^{(2)}(\omega;r_*,r_*')$, is proportional to $(A_{\rm out}/A_{\rm in})u^{\rm up}(\omega,r')$; both the $u^{\rm up}$ solution and $A_{\rm in}$ carry a branch cut along the negative imaginary axis (denoted by $\mathcal{C}_{\downarrow}$ in figure), while $A_{\rm out}$ has a branch cut on the positive imaginary axis. 
Therefore, $\tilde{\mathcal{G}}^{(2)}$ inherits branch cuts on both sides of the imaginary axis, with a common branch point at $\omega=0$, as discussed in Ref.~\cite{Su:2026fvj,Ma:2026qbq}. In addition, also $\tilde{\mathcal{G}}^{(2)}$ has a meromorphic pole at the origin~\cite{DeAmicis:2026tus}. Finally, the zeros of $A_{\rm in}(\omega)$ generate the usual quasinormal-mode poles in the lower half plane, $\omega=\omega_n$~\cite{Leaver:1986gd} (denoted by black dots in figure).

Focusing on the $\ell=2$ solution, the local expansion of the MST solution around $\omega=0$ can be organized as
\begin{equation}
\tilde{\mathcal{G}}^{(1,2)}(\omega;r_*,r_*')=\tilde{\mathcal{G}}^{(1,2),\,\rm pole}(\omega;r_*,r_*')+\tilde{\mathcal{G}}^{(1,2),\,\rm sbp}(\omega;r_*,r_*')+\tilde{\mathcal{G}}^{(1,2),\,\rm bc}(\omega;r_*,r_*')\,.
\end{equation}
$\tilde{\mathcal{G}}^{(1,2),\,\rm pole}$ denotes the meromorphic pole, first investigated in Ref.~\cite{DeAmicis:2026tus} and structured as
\begin{equation}
     \tilde{\mathcal{G}}^{(1,2),\,\rm pole}(\omega;r_*,r_*')=\frac{c_{-3}^{(1,2)}(r_*')}{\bar \omega^3}+\frac{c_{-2}^{(1,2)}(r_*')}{\bar \omega^2}+\frac{c_{-1}^{(1,2)}(r_*')}  { \bar \omega}\,,
\end{equation}
As shown in Ref.~\cite{DeAmicis:2026tus}, the pole of order $\ell+1$ in the frequency domain yields, in the time domain, a polynomial in the observer retarded time $t-r_*$ of order $\ell$.
The overall $(\pm i \bar \omega)^{\pm i \bar \omega}$ factors appearing in the solution discussed in previous section  generate a hierarchy of logarithms when expanded in a neighborhood of the origin, together with successive powers of $\bar \omega$. At the first orders, these logarithms multiply negative powers of $\bar\omega$, giving rise to singular branch point terms, denoted by $\tilde{\mathcal{G}}^{(1,2),\,\rm sbp}$. $\tilde{\mathcal{G}}^{(1,2),\,\rm sbp}$ possesses the following structure
\begin{equation}
     \tilde{\mathcal{G}}^{(1,2),\,\rm sbp}(\omega;r_*,r_*')={c_{-1,1}^{(1,2)}(r_*') \log(i\bar \omega)\over \bar \omega^2}+{c_{-2,1}^{(1,2)}(r_*') \log(i\bar \omega)+c_{-2,2}^{(1,2)}(r_*') \log(i\bar \omega)^2\over \bar \omega}\,.
     \label{eq:G_sing_example_mst}
\end{equation}
In the present work, we will present for the first time the exact time domain behavior associated with the spectral feature in the above.
Note that only the sum of the pole and singular branch point contributions, i.e. the total contribution of the singularity at $\omega=0$, is uniquely defined. The separation between the two depends on how the constant multiplying $i\omega$ in the logarithms is treated: for instance, rewriting $\log(i\bar\omega)=\log(iM\omega)+\log 2$ moves terms proportional to $\log 2$ from $\tilde{\mathcal{G}}^{(1,2),\,\rm sbp}$ to $\tilde{\mathcal{G}}^{(1,2),\,\rm pole}$ (see also Sec.~\ref{subsec:PM_comparison}).

Finally, locally integrable powers of $\bar \omega^n\log(i \bar\omega)^m$ are present, yielding a branch cut contribution which is integrable in $\omega=0$, and denoted by $\tilde{\mathcal{G}}  ^{(1,2),\,\rm bc}$. 
For these contributions, we will provide a small-frequency approximation which yields a time domain signal which is accurate only for compact sources at large distances.
Note that the discussion in this section relied on the MST solutions of the Regge-Wheeler equation. However, the spectral structure of the odd sector carries over unchanged to the even one through Chandrasekhar's transformations~\cite{Chandrasekhar:1985kt}. 
According to these transformations, the \textit{down} and \textit{up} even modes (which we will denote as $u^{\rm down/up,\, Z}$) can be found from the Regge-Wheeler ones, $u^{\rm down/up,\, RW}$, as
\begin{equation}
u^{\rm down/up,\, Z}(\bar\omega, \bar r')=\frac{1}{\mu^2(\mu^2+2)\mp 6i\bar\omega}\left[\mu^2(\mu^2+2)+\frac{18f(\bar r')}{\bar r'(\mu^2\bar r'+3)}+6\frac{d}{d\bar r_*'}\right]u^{\rm down/up,\, RW}(\bar \omega, \bar r')\,, 
\end{equation}
where $\mu^2=(\ell-1)(\ell+2)$. For the scattering amplitudes, instead, one has
\begin{equation}
A_{\rm in}^{\rm Z}(\bar \omega)=A_{\rm in}^{\rm RW}(\bar \omega)\,,\qquad
A_{\rm out}^{\rm Z}(\bar \omega)=\frac{\mu^2(\mu^2+2)+6i\bar \omega}{\mu^2(\mu^2+2)-6i\bar \omega}\,A_{\rm out}^{\rm RW}(\bar\omega) \, .
\end{equation}
It follows that the two causal components of the Green's function $\tilde{G}^{(1),(2)}(\bar \omega;\bar r_*,\bar r_*')$ transform the same way under Chandrasekhar's transformation; in particular (recalling that we are in the limit $\bar r_*\gg \bar r_*'$)
\begin{equation}
\tilde{G}^{(1)/(2),\, \rm Z}(\bar \omega;\bar r_*,\bar r_*')=\frac{1}{\mu^2(\mu^2+2)- 6i\bar\omega}\left[\mu^2(\mu^2+2)+\frac{18f(\bar r')}{\bar r'(\mu^2\bar r'+3)}+6\frac{d}{d\bar r_*'}\right]\tilde{G}^{(1)/(2),\, \rm RW}(\bar \omega;\bar r_*,\bar r_*')\, .
\end{equation}
The operator relating the Green's function components in the even and odd sectors is: i) analytic everywhere except for a simple pole at the algebraically special frequency $\bar\omega=-i\mu^2(\mu^2+2)/6$, in the lower half plane; ii) non-vanishing at $\bar\omega=0$. Hence, applying Chandrasekhar's transformation does not alter the spectral structure giving rise to the prompt; it can only change the radial coefficients of each of these features.

\section{Small frequency expansion with exact radial dependence}
\label{sec:small_freq}

As shown by Leaver~\cite{Leaver:1986gd}, it is possible to recast the frequency-domain Regge-Wheeler equation into a \textit{generalized spheroidal wave equation}, and to write its solution through different series representations.
For instance, the solutions can be written as an infinite superposition of Coulomb wave functions, or as series of hypergeometric functions. The MST formalism~\cite{Mano:1996vt} combines these two representations in order to build the modes $u^{\rm in,up,down}$. This approach is quite useful to study the Green’s function along the imaginary axis, numerically.
The aim of this work is to find a complete closed form expression for the prompt component, at small frequencies. We could follow the same method of Ref.~\cite{DeAmicis:2026tus}, and expand the MST solutions in small frequencies. However, as discussed therein, working at a fixed order in $\mathcal{O}[(\omega M)^n]$, implies also a far zone approximation of $\mathcal{O}[(M/r)^n]$.
We instead apply a method that allows us to work at small frequencies, without automatically including a large $r$ limit as well, so that our final result will be valid for all positions of the source.
Following Ref.~\cite{Rosato:2025rtr},
we expand the Regge-Wheeler equation itself in
$\bar\omega$ and solve the radial problem exactly at each perturbative order.
We specialize to odd $\ell=2$ gravitational perturbations, the
method however can be straightforwardly generalized to other multipoles and perturbations.
In terms of the dimensionless variables introduced in
Eq.~\eqref{eq:dimensionless_frequency}, the Regge-Wheeler equation reads
\begin{equation}
f\frac{d}{d\bar r}\left(f\frac{d}{d\bar r}u(\bar{\omega},\bar{r})\right)+\left[\bar\omega^2-f\left(\frac{6}{\bar r^2}-\frac{3}{\bar r^3}\right)\right]u(\bar{\omega},\bar{r})=0\,,\qquad f=1-\frac{1}{\bar r}\,.
\label{eq:RW_dimensionless}
\end{equation}
In order to construct the down solution, we adopt the following substitution
\begin{equation}
u^{\rm down}(\bar{\omega},\bar{r})=e^{-i\omega r_*}h(\bar{\omega},\bar{r})\,,
\label{eq:down_ansatz}
\end{equation}
and correspondingly for the up solution.
Eq.~\eqref{eq:RW_dimensionless} then becomes
\begin{equation}
\mathcal L_0h(\bar{\omega},\bar{r})-2i\bar\omega\,\bar r^3\,h'\!(\bar{\omega},\bar{r})=0\,,\qquad{\rm with}\qquad
\mathcal L_0=\bar r^2(\bar r-1)\frac{d^2}{d\bar r^2}+\bar r\frac{d}{d\bar r}+3-6\bar r\, ,
\label{eq:reduced_RW_L0}
\end{equation}
where we used $(\cdot)'$ to denote differentiation with respect to $\bar{r}$.
In the small frequency regime, the term proportional to $\bar\omega$  is an effective source for the static operator $\mathcal L_0$. For the moment, we leave the normalization unspecified and we will comment on it in the following section. The perturbative solution has the following structure
\begin{equation}
 h(\bar{\omega},\bar{r})=C(\bar\omega)\sum_{k=0}^{\infty}\bar\omega^k\,h_k(\bar{\omega},\bar{r})\,,
\label{eq:local_h_expansion}
\end{equation}
where the overall frequency dependent coefficient $C(\bar\omega)$ will be fixed by matching to the far region solution. The functions $h_k$ can have a residual nonanalytic dependence on frequency; they schematically will be written as a superposition of $a_{k,j}(\bar\omega)\, h_{k,j}(\bar r)$ terms, for some coefficients $a_{k,j}(\bar\omega)$ that  may contain logarithms of $\bar\omega$, but no additional power law scalings, and that will be fixed in the next section.
Substituting Eq.~\eqref{eq:local_h_expansion} into the radial equation gives
\begin{equation}
\mathcal L_0 h_0=0\,,\qquad\mathcal L_0 h_k=+2i\bar r^3 h_{k-1}',\qquad k\geq1\,.
\label{eq:local_hierarchy}
\end{equation}
The homogeneous static equation $\mathcal L_0y=0$ admits the two independent
solutions
\begin{equation}
P(\bar r)=\bar r^3\,,\qquad Q(\bar r)=-\bar r^3\log\left(1-\frac{1}{\bar r}\right)-\bar r^2-\frac{\bar r}{2}-\frac{1}{3}-\frac{1}{4\bar r}\,.
\label{eq:L0_PQ}
\end{equation}
Since the down solution possesses a plane-wave behavior at infinity, we set
\begin{equation}
    h_0=c_0 Q(\bar r)\,,
\end{equation}
as $P(\bar r)$ diverges at infinity, while  $Q(\bar r)$ is regular. Each equation with $k\geq1$ can be then written as
\begin{equation}
h_k(\bar{\omega},\bar{r})=h_k^{\rm p}(\bar{\omega},\bar{r})+A_k(\bar\omega)P(\bar r)+B_k(\bar\omega)Q(\bar r),
\qquad k\geq1\, ,
\label{eq:hk_general_homogeneous}
\end{equation}
where $h_k^{\rm p}$ denotes the particular solution of the corresponding inhomogeneous equation. At each order, regularity at infinity fixes one of the two constants $A_k$ and $B_k$, while the other must be determined separately as discussed in Sec.~\ref{subsec:matching}. In order to compute the next orders it is useful to notice the following property of Eq.~\eqref{eq:reduced_RW_L0}
\begin{equation}
    \mathcal{L}_0 \left( \bar r_*  Q(\bar r)\right)=2 \bar r^3 Q'(\bar r)\,.
\end{equation}
From this relation one can easily build the particular solutions of the recurrence relation. By imposing regularity at infinity, one then gets
\begin{equation}
    h_1(\bar\omega,\bar r)= c_1(\bar\omega)\, Q(\bar r)+i c_0 \bar r_* Q(\bar r)\,,
\end{equation}
and 
\begin{equation}\label{eq:h_order2}
    h_2(\bar\omega,\bar r)= c_2(\bar\omega)\, Q(\bar r)+i c_1(\bar\omega)\, \bar r_* Q(\bar r)\,-{c_0 \over 2} \bar r_*^2Q(\bar r)+c_0 W(\bar r)\,,
\end{equation}
with $W(\bar r)$ given in App.~\ref{app:higherorders}.

\subsubsection{Asymptotic matching}\label{subsec:matching}

The $u^{\rm down}$ solution introduced in this section (Eqs.~\eqref{eq:down_ansatz} and ~\eqref{eq:local_h_expansion} 
) is not sufficient on its own to fix the normalization corresponding to a unit-amplitude ingoing wave at spatial infinity. 
Indeed, the small frequency expansion $e^{i\omega r_*}=1+i\omega r_*+\mathcal O(\omega^2 r_*^2)$ breaks down as $r\to\infty$, where $\omega r_*$ is no longer a small quantity. 
We therefore fix the normalization of the ingoing wave by matching to a far-zone solution, as in Ref.~\cite{Starobinskii:1973vzb}. 
For the latter, we use the MST solution as defined in Sec.~\ref{subsec:MST_solution}. \footnote{Note that other solutions valid in the far zone regime can be employed as well.}.

The matching is performed in the overlap region
\begin{equation}
1\ll\bar r\ll|\bar\omega|^{-1}\,.
\label{eq:matching_region}
\end{equation}
We can then fix the following quantities
\begin{equation}
\begin{split}
C(\bar \omega)={1 \over \bar \omega^2}\,,\quad c_0 =-15\,,\quad c_1(\bar \omega) =-15 i\left(\log(i\bar\omega)+c_E\right)\,, \quad\\c_2(\bar \omega) =\frac{15}{2}\left(\log(i\bar\omega)+c_E\right)^2-\frac{107}{14}\left(\log(i\bar\omega)+c_E\right)
+\frac{498157}{11760}-\frac{5\pi^2}{4}\,,
\end{split}
\label{eq:match_coeffs}
\end{equation}
where
\begin{equation}
c_E=\gamma_E+\log2-\frac{5}{3}\,.
\label{eq:c_constant}
\end{equation}
It follows that
\begin{align}
u^{\rm down}(\bar{\omega},\bar{r})=&\notag e^{-i\omega r_*}\left\{Q(\bar r)\left[-\frac{15}{\bar\omega^2}-\frac{15i}{\bar\omega}\left(\log(i\bar\omega)+c_E+\bar r_*\right)\right.\right.\\&\left.\left.\quad \quad\quad +\frac{15}{2}\left(\log(i\bar\omega)+c_E+\bar r_*\right)^2-\frac{107}{14}\left(\log(i\bar\omega)+c_E\right)+\frac{498157}{11760}-\frac{5\pi^2}{4}\right]-15W(\bar r)\right\}+\mathcal O\!\left(\bar\omega\log^3\bar\omega\right).
\label{eq:udown_small_frequency}
\end{align}
The up solution follows directly from Eq.~\eqref{eq:down_from_up},
\begin{align}
u^{\rm up}(\bar{\omega},\bar{r})=&e^{+i\omega r_*}\left\{Q(\bar r)\left[-\frac{15}{\bar\omega^2}+\frac{15i}{\bar\omega}\left(\log(-i\bar\omega)+c_E+\bar r_*\right)\right.\right.\notag\\&\left.\left.\quad \quad+\frac{15}{2}\left(\log(-i\bar\omega)+c_E+\bar r_*\right)^2-\frac{107}{14}\left(\log(-i\bar\omega)+c_E\right)+\frac{498157}{11760}-\frac{5\pi^2}{4}\right]-15W(\bar r)\right\}+\mathcal O\!\left(\bar\omega\log^3\bar\omega\right).
\label{eq:uup_small_frequency}
\end{align}

\subsubsection{Small frequency Green's function}

To construct the second Green's function contribution $\tilde{G}^{(2)}$ we also require the
reflection amplitude, obtained by expanding in small frequencies the MST formulas in Eqs.~\eqref{eq:Aout_manifest} and~\eqref{eq:Ain_manifest}
\begin{equation}
\begin{split}
&\frac{A_{\rm out}}{A_{\rm in}}
=-1-i\bar\omega\left(\log(i\bar\omega)+\log(-i\bar\omega)+2c_E\right)\\&\hspace{2cm}
+\bar\omega^2\left[
\frac{\left(\log(i\bar\omega)+\log(-i\bar\omega)+2c_E\right)^2}{2}
-\frac{107}{210}\left(\log(i\bar\omega)-\log(-i\bar\omega)\right)
\right]
+\mathcal O\!\left(\bar\omega^3\log^3\bar\omega\right)\,.
\end{split}
\label{eq:AoutAin_small_frequency}
\end{equation}
So that the small frequency Green's function contributions can be written as
\begin{equation}
\begin{split}
&\tilde{\mathcal G}^{(1)}=\frac{15iMQ(\bar r)}{\bar\omega^3}-\frac{15MQ(\bar r)}{\bar\omega^2}\left(\log(i\bar\omega)+c_E+\bar r_*\right)\\&\quad-\frac{iM}{\bar\omega}\left\{Q(\bar r)\left[\frac{15}{2}\left(\log(i\bar\omega)+c_E+\bar r_*\right)^2-\frac{107}{14}\left(\log(i\bar\omega)+c_E\right)+\frac{498157}{11760}-\frac{5\pi^2}{4}\right]-15W(\bar r)\right\}+\mathcal O\!\left(\log^3\bar\omega\right)\, ,
\end{split}\label{eq:G1_small_frequency}
\end{equation}

\begin{equation}
\begin{split}
&\tilde{\mathcal G}^{(2)}=-\frac{15iMQ(\bar r)}{\bar\omega^3}+\frac{15MQ(\bar r)}{\bar\omega^2}\left(\log(i\bar\omega)+c_E-\bar r_*\right)\\&\quad+\frac{iM}{\bar\omega}\left\{Q(\bar r)\left[\frac{15}{2}\left(\log(i\bar\omega)+c_E-\bar r_*\right)^2-\frac{107}{14}\left(\log(i\bar\omega)+c_E\right)+\frac{498157}{11760}-\frac{5\pi^2}{4}\right]-15W(\bar r)\right\}+\mathcal O\!\left(\log^3\bar\omega\right)\, ,
\end{split}\label{eq:G2_small_frequency}
\end{equation}
where the dependence on $\log(-i\bar\omega)$ cancels completely in $\mathcal G^{(2)}$ at these orders.
Truncating the ansatz in Eq.~\eqref{eq:local_h_expansion} at $k=2$ order, we obtained 
Eqs.~\eqref{eq:G1_small_frequency} and \eqref{eq:G2_small_frequency} which completely encompass the ``singular'' structure of the Green's function around the origin; these equations are a complete description of the meromorphic pole and the singular branch point, valid at every location $r'$ of the source.
Higher orders in the small $\omega$ expansion are needed only to cover a portion of the branch cut of $\tilde{G}^{(2)}$ along the positive imaginary axis; we explore these orders in the next subsection.

\subsection{Higher orders in the small frequency expansion}
\label{subsec:higher_orders}

In order to obtain higher orders in the perturbative scheme introduced in the previous section, we start by considering an ansatz for the \textit{down}-mode different from the one in Eq.~\eqref{eq:down_ansatz}.
The Regge-Wheeler equation in Eq.~\eqref{eq:RW_dimensionless} can be re-arranged as
\begin{equation}
   \mathcal L_0\,u(\bar{\omega},\bar{r})=-\bar\omega^2\frac{\bar r^4}{\bar r-1}\,u(\bar{\omega},\bar{r}) \, ,
\end{equation}
so that the frequency dependent term enters at $\mathcal{O}(\bar\omega^2)$.
Hence, without factoring out $e^{-i\omega r_*}$ from $u^{\rm down}$, we can write the following ansatz for its small frequency behavior
\begin{equation}
    u^{\rm down}(\bar\omega,\bar r)=g(\bar\omega)\sum_{n=0}^{\infty} \bar \omega^{2n} X_n(\bar r)\,,
\end{equation}
where we introduced $g(\bar\omega)$ as a generic function of $\bar\omega$, independent of $\bar r$. At each order $X_n$ is determined up to a homogeneous solution, which is fixed by the asymptotic matching.
It follows 
\begin{equation}
    \mathcal{L}_0 \, X_n(\bar{r})=-{\bar r^4 \over \bar r -1} \, X_{n-1}(\bar{r})\,.
\end{equation}

This ansatz can be mapped into the one in Eq.~\eqref{eq:local_h_expansion}, to connect the $X_n(\bar r)$ and $g(\bar\omega)$ functions with $C(\bar\omega)$ and $h_k(\bar\omega,\bar{r})$ in Eq.~\eqref{eq:local_h_expansion}, as
\begin{equation}
    h(\bar\omega,\bar{r})=e^{i \bar{\omega} \bar{r}_*} u^{\rm down}(\bar\omega,\bar{r})=e^{i \bar{\omega} \bar{r}_*}g(\bar\omega)\sum_{n} \bar \omega^{2n} X_n(\bar r)\,.
\end{equation}
We write $g(\bar\omega)=C(\bar\omega)\sum_{n=0}^{\infty}\bar\omega^n \, c_n(\bar\omega)$, where the $c_n(\bar\omega)$ coefficients can contain logarithms of $\bar\omega$, but no additional power-law scalings in the frequency. Moreover, $c_{0,1,2}$ are the same coefficients as defined in Eq.~\eqref{eq:match_coeffs}.
Consequently, the contribution generated by our ansatz takes the form
\begin{equation}
[C(\bar\omega )]^{-1}\,h(\bar\omega,\bar r)=\sum_{k=0}^{\infty}\bar\omega^k h_k(\bar r;\bar\omega)=e^{i\bar\omega\bar r_*}\left(\sum_{n=0}^{\infty}c_n\bar\omega^n\right)\left[Q(\bar r)+\bar\omega^2W(\bar r)+\bar\omega^4V(\bar r)+\bar\omega^6U(\bar r)+\cdots\right]\,.
\label{eq:higher_order_structure}
\end{equation}
with the radial functions $X_0(\bar r)=Q(\bar r),\,X_1(\bar r)=W(\bar r),\,X_2(\bar r)=V(\bar r),\,... $ entering in the above satisfying
\begin{equation}
\mathcal L_0W=-\frac{\bar r^4}{\bar r-1}Q,\qquad \mathcal L_0V=-\frac{\bar r^4}{\bar r-1}W,\qquad \mathcal L_0U=-\frac{\bar r^4}{\bar r-1}V,\qquad\ldots
\label{eq:even_radial_hierarchy}
\end{equation}
The coefficients setting the contribution of the homogeneous solutions $P(\bar r)$ and $Q(\bar r)$ in $X_0(\bar r)$ and $X_1(\bar r)$ are fixed by the already computed $h_0(\bar \omega, \bar r)$ and $h_2(\bar \omega, \bar r)$, since $c_{0,1,2}$ are those of Eq.~\eqref{eq:match_coeffs}. The coefficient setting the $P(\bar r)$ contribution in $X_2=V(\bar r)$ (the highest order we computed explicitly) is fixed by requiring the absence of a $\bar r^3$ term at large $\bar r$, while the coefficient of $Q(\bar r)$ can be chosen freely, since it is compensated by a redefinition of $c_4$ and $c_5$ through the order considered here; our choice is given in App.~\ref{app:higherorders}.

On the right-hand side of Eq.~\eqref{eq:higher_order_structure}, a new radial function appears only at every second order in $\bar\omega$. It follows that odd orders $h_{2k+1}(\bar\omega,\bar r)$ depend only on radial functions already present at the even order $h_{2k}(\bar\omega,\bar r)$.
%
Expanding Eq.~\eqref{eq:higher_order_structure}, the next three coefficients are
\begin{equation}
h_3=Q(\bar r)\left(c_3+i c_2\bar r_*-\frac{c_1}{2}\bar r_*^2-\frac{i c_0}{6}\bar r_*^3\right)+W(\bar r)\left(c_1+i c_0\bar r_*\right)\, ,
\label{eq:h_order3}
\end{equation}
\begin{equation}
h_4=Q(\bar r)\left(c_4+i c_3\bar r_*-\frac{c_2}{2}\bar r_*^2-\frac{i c_1}{6}\bar r_*^3+\frac{c_0}{24}\bar r_*^4\right)+W(\bar r)\left(c_2+i c_1\bar r_*-\frac{c_0}{2}\bar r_*^2\right)+c_0V(\bar r)\, ,
\label{eq:h_order4}
\end{equation}
\begin{equation}
h_5=Q(\bar r)\left(c_5+i c_4\bar r_*-\frac{c_3}{2}\bar r_*^2-\frac{i c_2}{6}\bar r_*^3+\frac{c_1}{24}\bar r_*^4+\frac{i c_0}{120}\bar r_*^5\right)+W(\bar r)\left(c_3+i c_2\bar r_*-\frac{c_1}{2}\bar r_*^2-\frac{i c_0}{6}\bar r_*^3\right)+V(\bar r)\left(c_1+i c_0\bar r_*\right)+\frac{i}{15}P(\bar r)\,.
\label{eq:h_order5}
\end{equation}
At fifth order the asymptotic matching requires a contribution from the second independent solution, reading $\frac{i}{15}P(\bar r)$: without it, $h_5$ would contain the term $-i\bar r^3/15$ at large $\bar r$, which is absent in the MST expansion in the overlap region $1\ll \bar r \ll |\bar\omega|^{-1}$.

The remaining coefficients $c_3,c_4$ and $c_5$ are fixed by matching the large $\bar r$ behavior of the local solution to the small frequency MST solution in the overlap region~\eqref{eq:matching_region}. Their explicit expressions are reported in App.~\ref{app:higher_order_matching}.

The singular part of the Green's function was given explicitly in Eqs.~\eqref{eq:G1_small_frequency} and~\eqref{eq:G2_small_frequency}. Here we list the first orders of the non singular contributions
\begin{equation}
\begin{aligned}
\tilde{\mathcal G}^{(1),\,\rm bc}=&M\sum_{k=0}^{3}c_{0k}^{(+)}(\bar r)\big[\log(i\bar\omega)+c_E\big]^k+iM\bar\omega\sum_{k=0}^{4}c_{1k}^{(+)}(\bar r)\big[\log(i\bar\omega)+c_E\big]^k\\
&+M\bar\omega^2\sum_{k=0}^{5}c_{2k}^{(+)}(\bar r)\big[\log(i\bar\omega)+c_E\big]^k+\mathcal O\!\left(\bar\omega^3\log^6\bar\omega\right).
\end{aligned}
\label{eq:G1_higher}
\end{equation}
For the second contribution, after multiplication by $A_{\rm out}/A_{\rm in}$ all dependence on $\log(-i\bar\omega)$ cancels through the order considered here, and we obtain
\begin{equation}
\begin{aligned}
\tilde{\mathcal G}^{(2),\,\rm bc}=&-M\sum_{k=0}^{3}c_{0k}^{(-)}(\bar r)\big[\log(i\bar\omega)+c_E\big]^k-iM\bar\omega\sum_{k=0}^{4}c_{1k}^{(-)}(\bar r)\big[\log(i\bar\omega)+c_E\big]^k\\
&-M\bar\omega^2\sum_{k=0}^{5}c_{2k}^{(-)}(\bar r)\big[\log(i\bar\omega)+c_E\big]^k+\mathcal O\!\left(\bar\omega^3\log^6\bar\omega\right).
\end{aligned}
\label{eq:G2_higher}
\end{equation}
The series expression of $A_{\rm out}/A_{\rm in}$ and the radial coefficients $c_{nk}^{(\pm)}$ are given explicitly in App.~\ref{app:MST_higher_orders} and App.~\ref{app:GF_higher_coefficients}, respectively. Equations~\eqref{eq:G1_higher} and~\eqref{eq:G2_higher} make the logarithmic hierarchy manifest: the new terms at orders $\bar\omega^0$, $\bar\omega^1$ and $\bar\omega^2$ contain logarithms up to third, fourth and fifth power, respectively.

\section{Time-domain structure of the low-frequency response}
\label{sec:time_domain}

The time-domain Green's function in our conventions reads
\begin{equation}
G(u-u';r_*')=\frac{1}{4\pi M}\int_{-\infty+i\epsilon}^{+\infty+i\epsilon}d\bar\omega\,
e^{-i\bar{\omega}(\bar{u}-\bar{u}')}\left[\tilde{\mathcal G}_1(\bar\omega,\bar{r}_*')
+e^{i\bar\omega\,2\bar{r}_*'}\tilde{\mathcal G}_2(\bar\omega,\bar{r}_*')\right]\, ,
\label{eq:time_domain_G12}
\end{equation}
where we introduced the retarded coordinate $u\equiv t-r_*$ and its counterpart in $M=1/2$ units $\bar{u}\equiv \bar{t}-\bar{r}_*$; primed coordinates refer to the source.
To compute the anti-transform integral along the real-$\omega$ axis, we perform an analytical continuation in the complex-$\omega$ plane, and use the residue theorem. In particular, we shift the integration line of a small quantity along the positive imaginary axis ($+i\epsilon$ in the above equation); then, we close the contours for $\tilde{G}^{(1)}$ and $\tilde{G}^{(2)}$ in different ways, according to the observer location $(\bar{t},\bar{r}_*)$ with respect to the source $(\bar{t}',\bar{r}_*')$, as follows
\begin{itemize}
    \item For $G^{(1)}$, the integrand has a branch cut along the positive imaginary axis, and an exponential behavior $e^{-i \bar\omega (\bar{u}-\bar{u}')}$. For $\bar{u}>\bar{u}'$, we can close its integration contour on the lower half plane, with a half circle of radius $|\omega|\rightarrow\infty$. The contribution of the high frequency arc then vanishes due to Jordan's lemma, and the only spectral features contributing to the time domain are at $\omega=0$, enclosed by a counterclockwise infinitesimal arc part of the contour. Along this infinitesimal arc, we can use the small-frequency expansion of $\tilde{\mathcal{G}}^{(1)}$. Then, two terms contribute to the time domain: the meromorphic pole, whose time domain behavior was found in Ref.~\cite{DeAmicis:2026tus}; and the singular branch point, which yields a novel time domain signature that we present here for the first time.
    \item 
    The integrand for $G^{(2)}$ has a branch cut along the positive imaginary axis, and an exponential behavior $e^{-i \bar\omega (\bar{u}-\bar{u}'-2\bar{r}_*')}$ (assuming $\bar{r}_*'>0$). 
    For $\bar{u}<\bar{u}'+2\bar{r}_*'$,
    we close its integration contour on the upper half plane, with: two quarters of circumference of radius $|\omega|\rightarrow\infty$, and two lines running on each side of the branch cut. 
    Hence, for $\bar{u}<\bar{u}'+2\bar{r}_*'$, the only contribution to the time domain signal comes from the branch cut, since the high-frequency-arc integrals vanish (Jordan's lemma), and the singular behaviors in $\omega=0$ are not included in the contour.  
    
    For $\bar{u}>\bar{u}'+2\bar{r}_*'$, instead, we close the contour of integration on the lower-half plane and include the singular spectral features in $\omega=0$ inside an infinitesimal arc.
\end{itemize}
The explicit expressions of the time-domain contributions discussed above, are given in the following. We will focus again on the $\ell=2$ multipole.

\subsection{Pole contribution}
\label{subsec:time_poles}

We first consider the purely meromorphic terms; these can be isolated in Eqs.~\eqref{eq:G1_small_frequency} and~\eqref{eq:G2_small_frequency} as
\begin{align}
\tilde{\mathcal G}^{(1),\,\rm pole}(\bar\omega,\bar r_*')&=
\frac{15iMQ(\bar r')}{\bar\omega^3}
-\frac{15MQ(\bar r')(c_E+\bar r_*')}{\bar\omega^2}\notag\\
&-\frac{iM}{\bar\omega}
\left\{Q(\bar r')\left[\frac{15}{2}(c_E+\bar r_*')^2-\frac{107}{14}c_E+\frac{498157}{11760}-\frac{5\pi^2}{4}\right]-15W(\bar r')\right\},
\\
\tilde{\mathcal G}^{(2),\,\rm pole}(\bar\omega,\bar r_*')&=
-\frac{15iMQ(\bar r')}{\bar\omega^3}
+\frac{15MQ(\bar r')(c_E-\bar r_*')}{\bar\omega^2}\notag\\
&+\frac{iM}{\bar\omega}
\left\{Q(\bar r')\left[\frac{15}{2}(c_E-\bar r_*')^2-\frac{107}{14}c_E+\frac{498157}{11760}-\frac{5\pi^2}{4}\right]-15W(\bar r')\right\}.
\label{eq:G1G2poles}
\end{align}
The anti-transforms of $e^{-i\bar{\omega}(\bar{t}-\bar{r}_*-\bar{t}'+\bar{r}_*')}\mathcal{G}^{(1)}$ and $e^{-i\bar{\omega}(\bar{t}-\bar{r}_*-\bar{t}'-\bar{r}_*')}\mathcal{G}^{(2)}$ can be computed through the residue theorem, yielding
\begin{align}
G^{(1),\,\rm pole}(\bar{u}-\bar{u}';\bar{r}_*')=&\Theta\left(\bar{u}-\bar{u}'\right)\times\notag\\
&\left[-\frac{15}{4}Q(\bar r')\left(\bar{u}-\bar{u}'-\bar r_*'-c_E\right)^2+\left(\frac{107}{28}c_E-\frac{498157}{23520}+\frac{5\pi^2}{8}\right)Q(\bar r')+\frac{15}{2}W(\bar r')\right],
\\
G^{(2),\,\rm pole}(\bar{u}-\bar{u}';\bar{r}_*')=&-\Theta\left(\bar{u}-\bar{u}'-2\bar r'_*\right)\times\notag\\
&\left[-\frac{15}{4}Q(\bar r')\left(\bar{u}-\bar{u}'-\bar{r}'_*-c_E\right)^2+\left(\frac{107}{28}c_E-\frac{498157}{23520}+\frac{5\pi^2}{8}\right)Q(\bar r')+\frac{15}{2}W(\bar r')\right]\,.
\label{eq:pole_G1G2_time}
\end{align}

The first contribution is activated at $\bar{u}>\bar{u}'$, whereas the second at $\bar{u}>\bar{u}'+2\bar{r}_*'$ with exactly the opposite amplitude. Hence the pole contribution has support only in the prompt interval and cancels identically after the delay $2\bar{r}_*'$.
The pole contribution valid at all source locations $\bar{r}'$, is
\begin{align}
G^{\rm pole}(\bar{u}-\bar{u}';\bar{r}_*')=&\Theta\left(\bar{u}-\bar{u}'\right)\Theta\left(\bar{u}'+2\bar r_*'-\bar{u}\right)\times\notag\\
&\left[-\frac{15}{4}Q(\bar r')\left(\bar{u}-\bar{u}'-\bar{r}_*'-c_E\right)^2+\left(\frac{107}{28}c_E-\frac{498157}{23520}+\frac{5\pi^2}{8}\right)Q(\bar r')+\frac{15}{2}W(\bar r')\right]\,.
\label{eq:pole_final_time}
\end{align}
In Sec.~\ref{subsec:PM_comparison}, we will compare this result with the one obtained in Ref.~\cite{DeAmicis:2026tus} with the Post-Minkowskian approximation.

\subsection{Singular branch point}
\label{subsec:time_sbp}

We now consider the singular branch point terms; they read
\begin{align}
\tilde{\mathcal G}^{(1),\,\rm sbp}(\bar\omega,\bar{r}_*')=&
-\frac{15MQ(\bar r'}{\bar\omega^2}\log(i\bar\omega)
-\frac{iMQ(\bar r')}{\bar\omega}
\left[\frac{15}{2}\log^2(i\bar\omega)
+\left(15(c_E+\bar r_*')-\frac{107}{14}\right)\log(i\bar\omega)\right],
\\
\tilde{\mathcal G}^{(2),\,\rm sbp}(\bar\omega,\bar{r}_*')=&
+\frac{15MQ(\bar r')}{\bar\omega^2}\log(i\bar\omega)
+\frac{iMQ(\bar r')}{\bar\omega}
\left[\frac{15}{2}\log^2(i\bar\omega)
+\left(15(c_E-\bar r_*')-\frac{107}{14}\right)\log(i\bar\omega)\right].
\label{eq:sbp_frequency_domain}
\end{align}
As discussed at the beginning of the section, we integrate $e^{-i\bar{\omega}(\bar{u}-\bar{u}')}\tilde{\mathcal{G}}^{(1)}$ along an infinitesimal arc enclosing $\omega=0$ swept counter-clockwise. 
Hence, we consider $\bar{\omega}=\epsilon\, e^{i\theta}$ and integrate the singular branch point term in $\tilde{G}^{(1)}$ over $\theta\in[\pi/2+\delta,5\pi/2-\delta]$, fixing $\epsilon,\,\delta \ll 1$; after the integration, we perform the limit $\delta\rightarrow 0$, obtaining
\begin{align}
G_{\epsilon}^{(1),\,\rm sbp}(\bar{u}-\bar{u}';\bar{r}_*')
=\Theta(\bar{u}-\bar{u}')\,Q(\bar r')\left\lbrace
-\frac{15}{2\epsilon}-\frac{15}{4}\log^2\epsilon
+\left[\frac{15}{2}(\bar{u}-\bar{u}'-\bar{r}_*')-\frac{15}{2}c_E+\frac{107}{28}\right]\log\epsilon
+\frac{5\pi^2}{4}\right\rbrace\,,
\label{eq:G1_sbp_circle_result}
\end{align}
To take the limit $\epsilon\rightarrow 0$, we have to combine this result with $G^{(2),\rm sbp}$.

For $\bar{u}<\bar{u}'+2\bar{r}_*'$, we integrate $\tilde{G}^{(2),}=e^{-i\bar{\omega}(\bar{u}-\bar{u}'-2\bar{r}_*')}\tilde{\mathcal G}^{(2)}$ on the upper half plane, with two lines of the contour running on each side of the branch cut along the positive imaginary axis: one of these integrals is performed for $\bar{\omega}=-\delta+is$ and the other for $\bar{\omega}=+\delta+is$, with $s\in[\epsilon,\infty)$ and $\delta\ll 1,\,\delta>0$. 
Let $\Delta \tilde{G}^{(2)}(s;\bar{r}_*')$ be the jump of the integrand across this branch cut in the limit $\delta\rightarrow0$, then
\begin{equation}
    G^{(2)}(\bar{u}-\bar{u}';\bar{r}_*')=\frac{i}{4\pi M}\Theta(\bar{u}'+2\bar{r}_*'-\bar{u})\int_{\epsilon}^{\infty}ds \,e^{s(\bar{u}-\bar{u}'-2\bar{r}_*')}\Delta \tilde{G}(s;\bar{r}_*') \, .
    \label{eq:G2_bc_generic_form}
\end{equation}
We cannot compute the above integral exactly and in closed form. However, we can use the small frequency limit in Eq.~\eqref{eq:sbp_frequency_domain}, to obtain an \textit{approximate} expression for the branch cut contribution to the time-domain waveform, as follows
\begin{equation}
G_{\epsilon}^{(2),\,\rm sbp}(\bar{u}-\bar{u}';\bar{r}_*')
=\Theta(\bar{u}'+2\bar{r}_*'-\bar{u})Q(\bar r')\int_\epsilon^\infty ds\,e^{s(\bar{u}-\bar{u}'-2\bar{r}_*')}
\left[\frac{15}{2s^2}
+\frac{1}{s}\left(\frac{15}{2}(\bar r_*-c_E-\log s)+\frac{107}{28}\right)\right]\, ,
\label{eq:G2_sbp_BC}
\end{equation}

Note that this approximation can be interpreted as an exact prediction for the singular branch point contribution. In fact, we can split the integral in Eq.~\eqref{eq:G2_bc_generic_form}, introducing a cutoff for the small frequency expansion, at intermediate frequencies. 
Then, we simply discard the high-frequency integral and any term depending on the cutoff, to keep only the $\omega=0$ contribution to the time domain. The intermediate to high frequency completion is left for future work.

Combining the small circle contribution from $\tilde{G}^{(1)}$ with the upper branch-cut contribution from $\tilde{G}^{(2)}$, all terms in $\epsilon$ cancel, so that we obtain
\begin{align}
G^{\rm sbp}(\bar{u}-\bar{u}';\bar{r}_*')=&\Theta\left(\bar{u}-\bar{u}'\right)\Theta\left(\bar{u}'+2\bar r_*'-\bar{u}\right)Q(\bar r')\times
\notag\\
&
\bigg\lbrace
-\frac{15}{4}[\log(\bar{u}'+2\bar r_*'-\bar{u})]^2
-\frac{1}{28}\log(\bar{u}'+2\bar r_*'-\bar{u})\, \left[457+210(\bar{u}-\bar{u}'-\bar{r}_*'-\log2)\right]
\notag\\
&
+\frac{5\pi^2}{8}
+\frac{\gamma_E}{28}(-457 + 105 \gamma_E + 105 \log4 - 210 \bar{r}_*')
-
\frac{15}{2}(\gamma_E-1)
(\bar{u}-\bar{u}'-2\bar{r}_*')
\bigg\rbrace
\label{eq:sbp_final_time}
\end{align}
For $\bar{u}>\bar{u}'+2\bar{r}_*'$,  the integration contour for $G^{(2)}$ is closed in the lower half plane, with a small infinitesimal arc around $\omega=0$. Then, the singular branch point contribution cancels exactly between $G^{(1)}$ and $G^{(2)}$.

\subsection{Locally integrable branch-cut contribution}
\label{subsec:time_bc}

The locally integrable branch cut contribution coming from $G^{(2)}$ can be computed by parametrizing the cut as $\bar\omega=is$, with $s>0$, its two sides are characterized by
\begin{equation}
\log(i\bar\omega)+c_E=\log s+c_E\pm i\pi .
\end{equation}
It is useful to introduce the general integrals
\begin{equation}
\mathcal I_{n,k}(\bar u-\bar u'-2\bar{r}_*')=\frac{i}{4\pi}\int_0^\infty ds\,e^{s(\bar u-\bar u'-2\bar{r}_*')}s^n\left[(\log s+c_E+i\pi)^k-(\log s+c_E-i\pi)^k\right]\,,
\label{eq:Ink_definition}
\end{equation}
with $n\geq0$ and $k\geq1$, that can be computed analytically.

The terms with $k=0$ in Eq.~\eqref{eq:G2_higher} are analytic across the cut and do not contribute. Hence, the locally integrable branch-cut contribution takes the following compact form
\begin{align}
G^{(2),\,\rm bc}(\bar{u}-\bar{u}';\bar{r}_*')=&-\Theta\left(\bar{u}-\bar{u}'\right)\Theta\left(\bar{u}'+2\bar r_*'-\bar{u}\right)\times\notag\\
&\left[\sum_{k=1}^{3}c_{0k}^{(-)}(\bar r')\,\mathcal I_{0,k}(\bar u-\bar u' -2\bar{r}_*')-\sum_{k=1}^{4}c_{1k}^{(-)}(\bar r')\,\mathcal I_{1,k}(\bar u-\bar u' -2\bar{r}_*')
-
\notag\right.\\
&\left.\sum_{k=1}^{5}c_{2k}^{(-)}(\bar r')\,\mathcal I_{2,k}(\bar u-\bar u' -2\bar{r}_*')+\mathcal O\!\left(\frac{\log^5(2\bar{r}_*'+\bar u'-\bar u)}{(2\bar{r}_*'+\bar u'-\bar u)^4}\right)\right]\,.
\label{eq:G2_bc_time}
\end{align}
In general, for fixed $n$ and $k$, $\mathcal I_{n,k}(x)$ is proportional to $(-x)^{-n-1}$ multiplied by a polynomial of degree $k-1$ in $\log(-x)$, in particular
\begin{equation}
\mathcal I_{n,k}(\bar u-\bar{u}'-2\bar{r}_*') = \frac{1}{(2\bar{r}_*'+\bar u'-\bar u)^{n+1}} \sum_{i=0}^{k-1} I_i \log(2\bar{r}_*'+\bar u'-\bar u)^i\,.
\label{eq:Ink_structure}
\end{equation}
where the coefficients $I_i$, which depend on $n$ and $k$, read
\begin{equation}
I_i=\frac{(-1)^{i+1}}{2\pi}\binom{k}{i}\sum_{p=0}^{k-i-1}\binom{k-i}{p}\,\Gamma^{(p)}(n+1)\,{\rm Im}\!\left[(c_E+i\pi)^{k-i-p}\right]\,,
\label{eq:Ii_definition}
\end{equation}
with $\Gamma^{(p)}$ the $p$-th derivative of the Gamma function.

In computing the branch-cut response, we neglected intermediate and high-frequencies and kept only the small-frequency contribution (the focus of this work).
In particular, Eq.~\eqref{eq:G2_higher} is a local expansion around $\bar\omega=0$ which, in general, is composed by an infinite number of terms. We truncated this expansion at order $\mathcal{O}(\bar\omega^3\log^6\bar\omega)$, obtaining the result in Eq.~\eqref{eq:G2_bc_time}.
At generic order $\bar\omega^n$, the expansion contains logarithms up to power $n+3$; the branch-cut discontinuity of each of these terms would have the following time-domain structure
\begin{equation}
\bar\omega^n\log^k(i\bar\omega)\quad\longrightarrow\quad\frac{1}{(2\bar{r}_*'+\bar u'-\bar u)^{n+1}}\left[1,\log(2\bar{r}_*'+\bar u'-\bar u),\ldots,\log^{k-1}(2\bar{r}_*'+\bar u'-\bar u)\right].
\label{eq:frequency_time_hierarchy}
\end{equation}
We conclude this section with more details on the nature of the approximation in Eq.~\eqref{eq:G2_bc_time}. The exact branch-cut contribution is given by Eq.~\eqref{eq:G2_bc_generic_form}, namely by the integral over $s$ of the exponential $e^{s(\bar u-\bar u'-2\bar r_*')}$ times the jump $\Delta\tilde G^{(2)}(s;\bar r_*')$. To obtain Eq.~\eqref{eq:G2_bc_time}, we kept the exponential exact, expanded the jump around $s=0$, which yields powers of $s$ multiplied by powers of $\log s$ (see Eq.~\eqref{eq:G2_higher}), and integrated each term over $s\in[0,\infty)$, obtaining the integrals in Eq.~\eqref{eq:Ink_definition}. This procedure is an application of Watson's lemma~\cite{bender1978}, which can be understood as follows. Since $2\bar r_*'+\bar u'-\bar u>0$ in the prompt interval, the exponential suppresses the integrand for $s\gtrsim(2\bar r_*'+\bar u'-\bar u)^{-1}$; hence, for large $2\bar r_*'+\bar u'-\bar u$, the integral only probes the jump at small $s$, where its expansion is accurate. Each term $s^n\log^j s$ of the expansion then yields $(2\bar r_*'+\bar u'-\bar u)^{-n-1}$ times a polynomial of degree $j$ in $\log(2\bar r_*'+\bar u'-\bar u)$, as in Eq.~\eqref{eq:Ink_structure}: higher powers of $s$ are suppressed by higher inverse powers of $2\bar r_*'+\bar u'-\bar u$, while the logarithms only give milder corrections. 
In this context, Watson's lemma states that, provided the jump grows at most exponentially for large $s$, the resulting series is an asymptotic expansion: truncating Eq.~\eqref{eq:G2_bc_time} at a given order, the error decreases faster than the last retained term as $2\bar r_*'+\bar u'-\bar u$ grows. Hence, as $2\bar r_*'+\bar u'-\bar u\rightarrow0$ (i.e., close to the end of the prompt interval), the error coming from the truncation becomes progressively larger. In particular, when $2\bar r_*'+\bar u'-\bar u\lesssim1$, i.e. when $2r_*'+u'-u$ is of order $M$, higher orders are no longer suppressed by inverse powers of $2\bar r_*'+\bar u'-\bar u$, and their inclusion is not expected to improve the approximation. This is consistent with the deterioration of the agreement at late retarded times discussed in Sec.~\ref{sec:results}.
\section{Results}
\label{sec:results}
\begin{figure*}[t]
\centering
\includegraphics[width=0.99\textwidth]{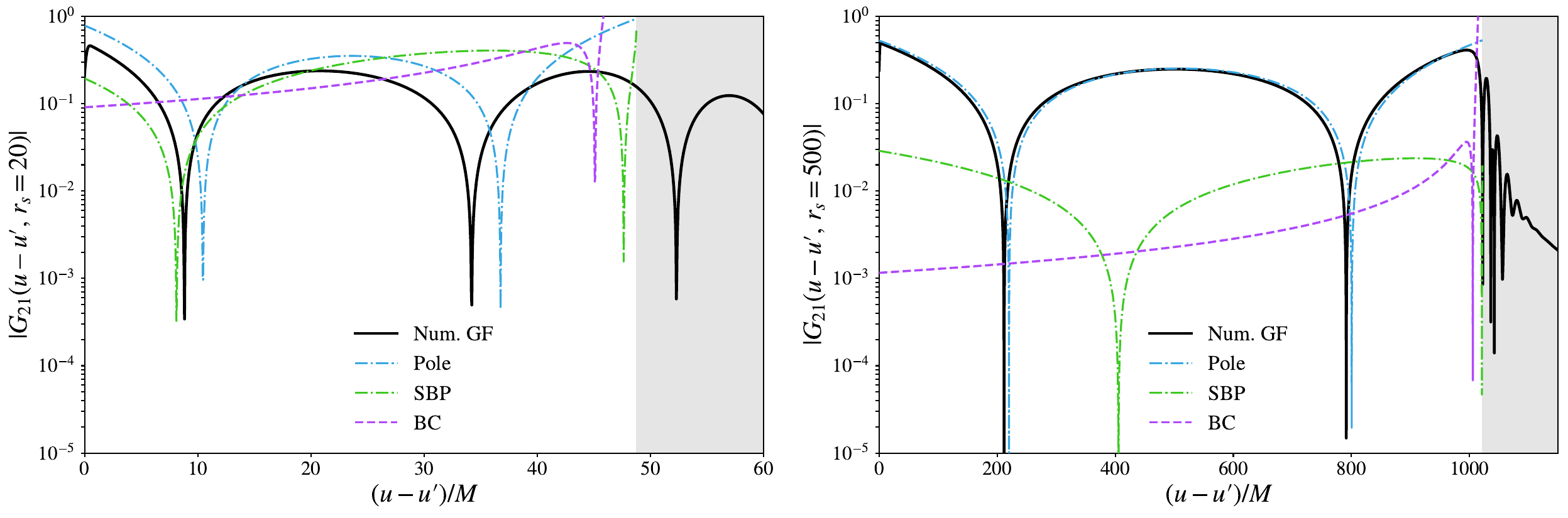}
\caption{Absolute value of the $(\ell,m)=(2,1)$ Green's function for sources located at $r'=20M$ (left panel) and $r'=500M$ (right panel), vs the observer retarded time $u=t-r_*$ shifted by the retarded time at the source $u'=t'-r_*'$. The black curves denote the full numerical Green's function. The remaining curves show different contributions to the prompt: the pole (dot-dashed, light blue), the singular branch point (SBP, dot-dashed, green), the locally integrable branch-cut (BC, dotted, lilac). The white region corresponds to the prompt interval $0<u-u'<2r_*(r')$, while the shaded region lies outside this interval.}
\label{fig:compare_components}
\end{figure*}

In this section we compare the analytical predictions obtained from the small-frequency expansion of the Green’s function with the corresponding numerical results.
We start by investigating the role of the different contributions we discussed in the previous section: pole, singular branch point and positive-imaginary-axis branch cut.
In Fig.~\ref{fig:compare_components}, we show the retarded-time evolution of these components, for sources located at $r'=20M,\,500M$.
When the source is far from the black hole ($r'=500M$), the singular branch point and branch cut signal are overall suppressed with respect to the pole. As a result, the prompt is mainly dominated by the pole and carries its overall morphology, in agreement with results of Ref.~\cite{DeAmicis:2026tus}. However, the singular branch point and branch cut contribution still yield a non-negligible impact on the location of the prompt zeros.
In fact, the pole is a polynomial in the observer retarded time, so at its zeros it gives suppressed contribution to the full waveform, with respect to singular branch point and branch cut: neglecting these additional components leads to the dephasing between the pole signal and numerical prompt identified in Ref.~\cite{DeAmicis:2026tus}. 
Moreover, still in the large $r'$ limit, the branch cut contribution grows in the time window during which the prompt is active, and eventually dominates over the pole, very close to the ringdown starting time.

As the source is moved closer ($r'=20M$), the singular branch point and branch cut become progressively more relevant: they are overall comparable in magnitude to the pole during most of the prompt evolution, with, again, the branch cut dominating completely for times close to the ringdown start.

\begin{figure*}[t]
\centering
\includegraphics[width=0.99\textwidth]{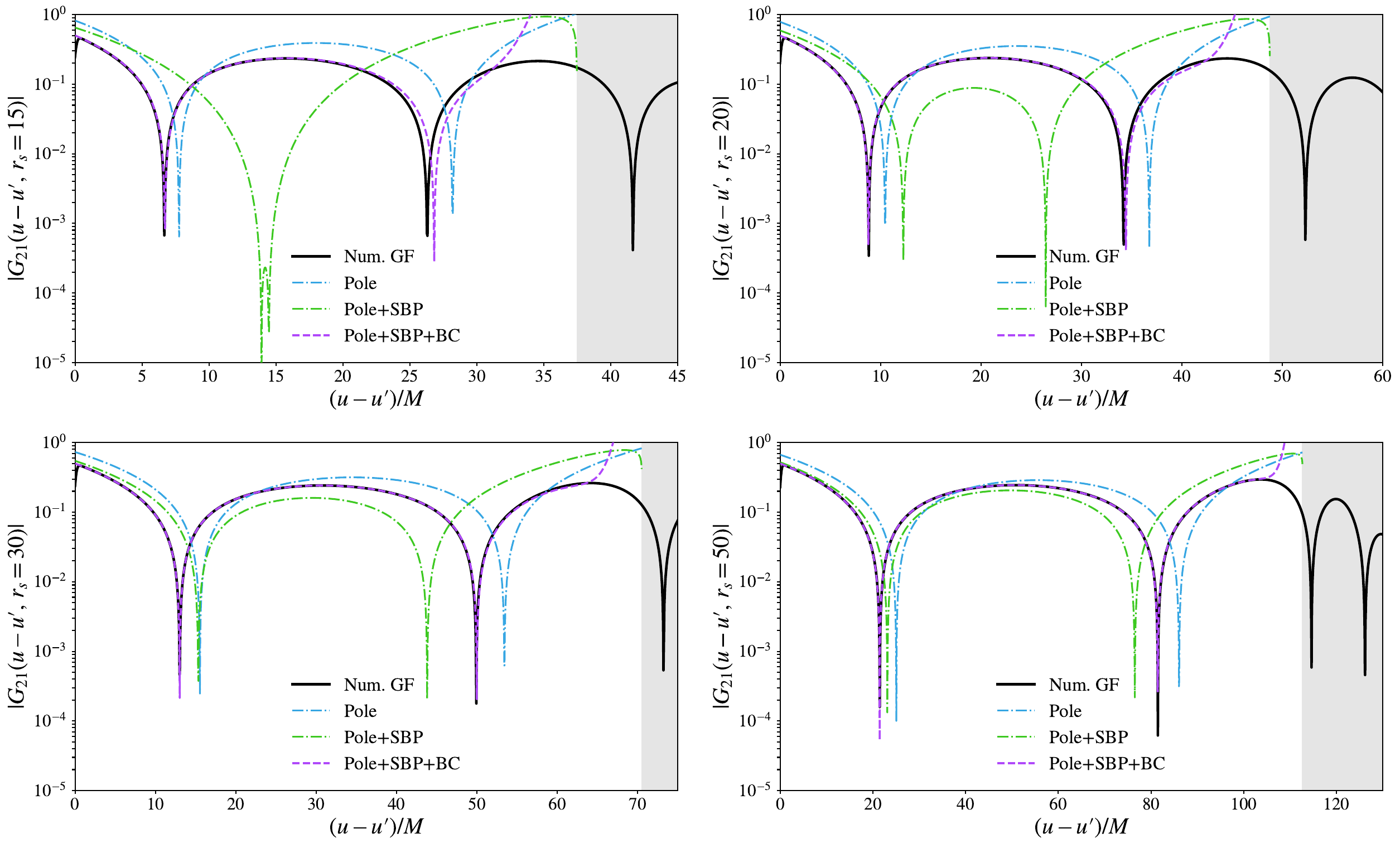}
\caption{Absolute value of the $(\ell,m)=(2,1)$ Green's function for sources located at $r'=15M$ (left upper panel), $r'=20M$ (right upper panel), $r'=30M$ (left lower panel) and $r'=50M$ (right lower panel), vs the observer retarded time $u=t-r_*$ shifted by the retarded time at the source $u'=t'-r_*'$. The black curves denote the full numerical Green's function. The remaining curves show successive analytic reconstructions obtained from the pole contribution alone (dot-dashed, light blue), after including the singular branch point contribution (SBP, dot-dashed, green), and after adding the locally integrable branch-cut contribution (BC, dotted, lilac). The white region corresponds to the prompt interval $0<u-u'<2r_*(r')$, while the shaded region lies outside this interval.}
\label{fig:compare_predictions}
\end{figure*}

\begin{figure*}[t]
\centering
\includegraphics[width=0.49\textwidth]{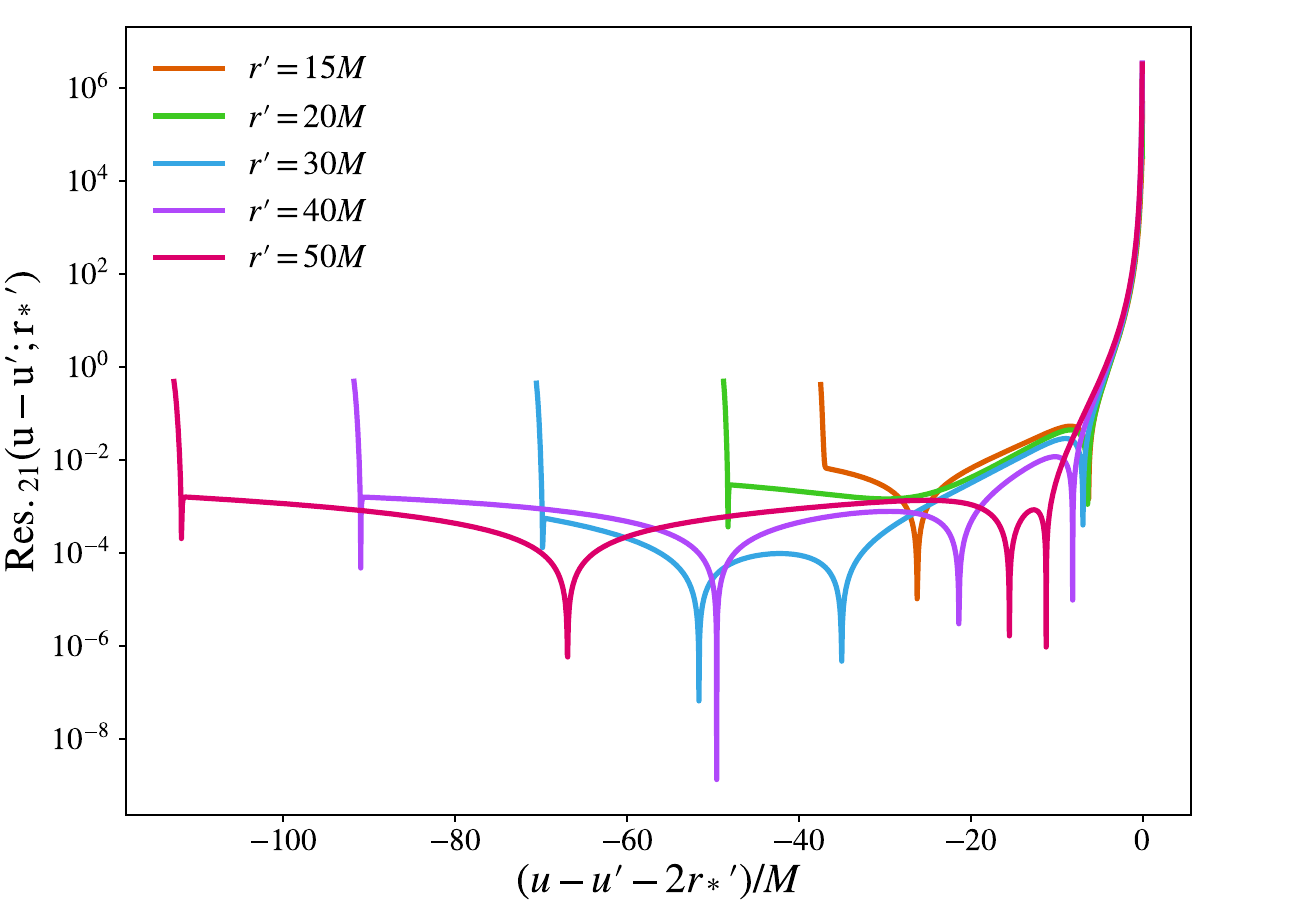}
\caption{Residuals as defined in Eq.~\eqref{eq:res_def} vs the quantity $x\equiv u-u'-2r_*'$, with $u=t-r_*$ observer retarded time and $u'=t'-r_*'$ retarded time at the source. 
Different colors denote the results for different locations of the source $r'$, as in the legend.}
\label{fig:res_fig}
\end{figure*}

Next, we sum the three contributions to the prompt that we identified, and compare the result against the numerical prompt response. In Fig.~\ref{fig:compare_predictions}, we show this comparison for sources at $r'=15M,\,20M,\,30M,\,50M$, starting with the prompt built only from the pole, then adding the singular branch point and finally adding both the singular branch point and the branch cut.
At $r'=50M$, the prompt prediction reproduces accurately the numerical result throughout most of the window during which the prompt is active; a mismatch arises towards the end of this window, right before the ringdown starts. 
As the source is moved closer and closer, the prediction fails sooner. 
The deterioration of the agreement at late times is related to the approximation adopted in evaluating the branch-cut integral. Indeed, the low frequency expansion on the branch cut only works as long as $e^{-{\rm Im}(\omega) (2r_*'-(u-u'))}$ is sufficiently small for ${\rm Im}(\omega)>0$ (equivalently, for $2r_*'-(u-u')$ sufficiently larger than $M$). In the late time portion of the prompt interval, however, $2r_*'-(u-u')$ becomes of order $M$, so that the approximation ceases to be valid. 
This effect impacts principally Green's functions for sources located close to the origin, for which the prompt interval is shorter. 
A more extended discussion on the topic was given in Sec.~\ref{subsec:time_bc}.
In particular, therein we show that the model we are using for the branch-cut contribution to the time domain is an asymptotic series in small $1/|x|$, where we define $x\equiv u-u'-2r_*'$.
An asymptotic series is accurate as long as each term $n$ is smaller than the previous one $n-1$.
If the series is truncated at order $n$ ($n=2$ in our case), there then exists a critical value $x_c$ such that, at $x=x_c$, the $n$-th order becomes comparable with the order $n-1$, and such that for $x>x_c$ the $n$-th order is larger than the previous one. It follows that for $x>x_c$ the asymptotic series in Sec.~\ref{subsec:time_bc} cannot be used to approximate the integral over the branch cut jump in Eq.~\eqref{eq:G2_bc_generic_form}. In general, we expect the exact value of $x_c$ to depend on $\bar{r}'$, since the coefficients of the asymptotic series in Eq.~\eqref{eq:G2_bc_time} are functions of both $x$ and $\bar{r}'$.

In Fig.~\ref{fig:res_fig}, we plot the residuals between the numerical prompt response and the low-frequency model (built summing over meromorphic pole, singular branch point and branch cut contribution) vs $x$, for different locations of the source $r'=15M,\,20M,\,30M,\,40M,\,50M$. The residuals are defined as the absolute value of the difference between the model and the numerical prompt, rescaled with the maximum value that the numerical prompt response reaches during its activation window
\begin{equation}
    \mathrm{Res}_{21}(u-u';r')\equiv \frac{|G_{21}^{\rm Model}(u-u';r')-G_{21}^{\rm Num.}(u-u';r')|}{\max\limits_{0<u-u'<2r_*'}|G_{21}^{\rm Num.}(u-u';r')|}\, .
    \label{eq:res_def}
\end{equation}
We see that, as $x$ increases and approaches $x=0$ (the end of the prompt activation window), all residuals approach a similar growing behavior.
This fast growth signals that the asymptotic series in Eq.~\eqref{eq:G2_bc_time} has stopped working, i.e. that $x>x_c$. For all the source locations considered, this happens in the last few $M$ of the prompt window, so that $x_c$ depends only weakly on $r'$. At earlier times, instead, the residuals do not collapse onto each other: they are larger for sources closer to the black hole, for which the model starts deviating from the numerical result well before the common growth sets in. We attribute this additional, $r'$-dependent deviation to the intermediate and high frequency contributions to the branch cut, which are neglected in our model.

\subsection{Comparison with Post-Minkowskian results}\label{subsec:PM_comparison}
\begin{figure*}[t]
\centering
\includegraphics[width=0.99\textwidth]{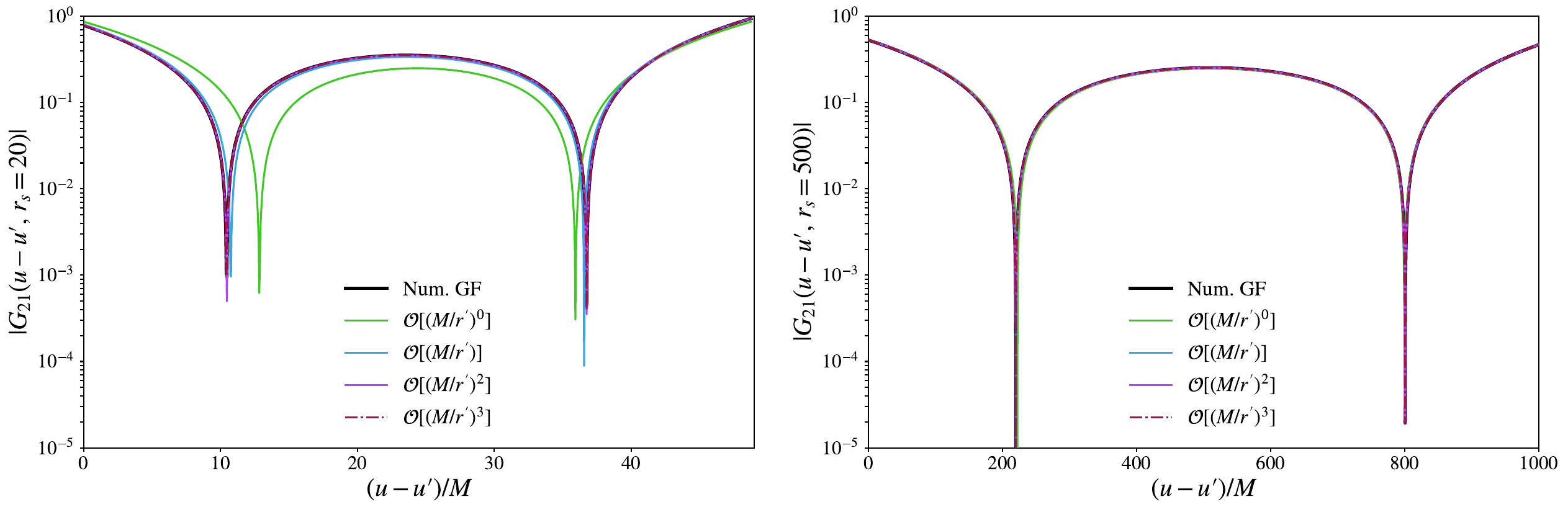}
\caption{Absolute value of the pole contribution for the $(\ell,m)=(2,1)$ Green's function, for sources located at $r'=20M$ (left panel) and $r'=500M$ (right panel), vs the observer retarded time $u=t-r_*$ shifted by the retarded time at the source $u'=t'-r_*'$. 
The black curves denote the result in Eq.~\eqref{eq:pole_final_time}, valid for generic location $r'$ of the source. 
This quantity is compared with the result of Ref.~\cite{DeAmicis:2026tus}, considering different post-Minkowskian orders up to the 3PM.}
\label{fig:compare_PM}
\end{figure*}

In Fig.~\ref{fig:compare_PM}, we compare the waveform obtained integrating the pole in $\omega=0$ as done in this work, with the Post-Minkowskian (PM) approximation of Ref.~\cite{DeAmicis:2026tus}, considering two different locations of the source $r'=20M,\,500M$.
Note that, working in $\bar{r}=r/(2M)$ variable implies moving some terms $\propto \log(2)$ in between the pole and the singular branch point; for this reason, in order to do the comparison, we re-derived Ref.~\cite{DeAmicis:2026tus} results in $\bar{r}$ variables. The complete prompt is of course unaffected by the choice of units, only individual contributions (namely pole and singular branch point) might be affected.
From the comparison, we see that the PM approximation holds quite well in both cases, and it converges to the prompt contribution in Eq.~\eqref{eq:pole_final_time}, computed under the assumption of generic source location $r'$.

\section{Discussion}
In this work, we derived a prediction for the low-frequency contribution to the time-domain prompt response in Schwarzschild spacetimes. Our results are generic and do not depend on the source location $r'$. With a series of numerical experiments, we show that they provide an accurate description of the prompt response for sources at $r'\gtrsim 50M$. Moving the source at closer distances will require adding additional contributions, namely the intermediate and high frequency part of the branch cut in the $\tilde{G}^{(2)}(\omega;r_*,r_*')$ component of the Green's function. We leave this for future work.

\section{Acknowledgements}
We are grateful to Enrico Cannizzaro and Paolo Pani for useful discussions, and for comments on the manuscript.
RFR acknowledges the hospitality of the Center of Gravity at the Niels Bohr Institute, where part of this work was carried out. M.De A. expresses her gratitude to Sapienza University of Rome for its kind hospitality during the central
stages of the paper’s preparation.
This work is partially supported by the MUR FIS2 Advanced Grant ET-NOW (CUP:~B53C25001080001), by the INFN TEONGRAV initiative and by Ermenegildo Zegna Founder's Scholarship.
This research was supported in part by
Perimeter Institute for Theoretical Physics. Research at Perimeter Institute is supported in part by the Government of Canada through the Department of Innovation, Science and Economic Development and by the Province of Ontario through the Ministry of Colleges and Universities. 

\bibliography{biblio}

@article{Regge:1957td,
    author = "Regge, Tullio and Wheeler, John A.",
    title = "{Stability of a Schwarzschild singularity}",
    doi = "10.1103/PhysRev.108.1063",
    journal = "Phys. Rev.",
    volume = "108",
    pages = "1063--1069",
    year = "1957"
}

@article{Leaver:1986gd,
    author = "Leaver, Edward W.",
    title = "{Spectral decomposition of the perturbation response of the Schwarzschild geometry}",
    doi = "10.1103/PhysRevD.34.384",
    journal = "Phys. Rev. D",
    volume = "34",
    pages = "384--408",
    year = "1986"
}

@article{Mano:1996mf,
    author = "Mano, Shuhei and Suzuki, Hisao and Takasugi, Eiichi",
    title = "{Analytic solutions of the Regge-Wheeler equation and the postMinkowskian expansion}",
    eprint = "gr-qc/9605057",
    archivePrefix = "arXiv",
    reportNumber = "OU-HET-246",
    doi = "10.1143/PTP.96.549",
    journal = "Prog. Theor. Phys.",
    volume = "96",
    pages = "549--566",
    year = "1996"
}

@article{Mano:1996vt,
    author = "Mano, Shuhei and Suzuki, Hisao and Takasugi, Eiichi",
    title = "{Analytic solutions of the Teukolsky equation and their low frequency expansions}",
    eprint = "gr-qc/9603020",
    archivePrefix = "arXiv",
    reportNumber = "OU-HET-238",
    doi = "10.1143/PTP.95.1079",
    journal = "Prog. Theor. Phys.",
    volume = "95",
    pages = "1079--1096",
    year = "1996"
}

@article{DeAmicis:2026tus,
    author = "De Amicis, Marina and Cannizzaro, Enrico",
    title = "{Post-Minkowskian expansion of the Prompt Response in a Schwarzschild background}",
    eprint = "2601.11706",
    archivePrefix = "arXiv",
    primaryClass = "gr-qc",
    month = "1",
    year = "2026"
}

@article{Su:2026fvj,
    author = "Su, Junquan and Khera, Neev and Casals, Marc and Ma, Sizheng and Chowdhuri, Abhishek and Yang, Huan",
    title = "{Decomposition of the Schwarzschild Green{\textquoteright}s function}",
    eprint = "2601.22015",
    archivePrefix = "arXiv",
    primaryClass = "gr-qc",
    doi = "10.1103/3n8r-8kbb",
    journal = "Phys. Rev. D",
    volume = "113",
    number = "10",
    pages = "104013",
    year = "2026"
}

@article{Rosato:2025rtr,
    author = "Rosato, Romeo Felice and Pani, Paolo",
    title = "{Universality of late-time ringdown tails}",
    eprint = "2505.08877",
    archivePrefix = "arXiv",
    primaryClass = "gr-qc",
    doi = "10.1103/4yvq-57x6",
    journal = "Phys. Rev. D",
    volume = "112",
    number = "2",
    pages = "024080",
    year = "2025"
}

@misc{NIST:DLMF,
         key = "{\relax DLMF}",
       title = "{\it NIST Digital Library of Mathematical Functions}",
         howpublished = "\url{https://dlmf.nist.gov/}, Release 1.2.8 of 2026-09-15",
         url = "https://dlmf.nist.gov/",
        note = "F.~W.~J. Olver, A.~B. {Olde Daalhuis}, D.~W. Lozier, B.~I. Schneider,
                R.~F. Boisvert, C.~W. Clark, B.~R. Miller, B.~V. Saunders,
                H.~S. Cohl, and M.~A. McClain, eds."}

@article{Rosato:2026moe,
    author = "Rosato, Romeo Felice and De Amicis, Marina and Pani, Paolo",
    title = "{Singular structures and causality of the Schwarzschild Green{\textquoteright}s function in the frequency domain}",
    eprint = "2603.20490",
    archivePrefix = "arXiv",
    primaryClass = "gr-qc",
    doi = "10.1103/58mx-v2wz",
    journal = "Phys. Rev. D",
    volume = "114",
    number = "2",
    pages = "024024",
    year = "2026"
}

@article{Starobinskii:1973vzb,
    author = "Starobinskii, A. A.",
    title = "{Amplification of waves during reflection from a rotating ''black hole''}",
    journal = "Sov. Phys. JETP",
    volume = "37",
    number = "1",
    pages = "28--32",
    year = "1973"
}

@article{LIGOScientific:2021sio,
    author = "Abbott, R. and others",
    collaboration = "LIGO Scientific, VIRGO, KAGRA",
    title = "{Tests of General Relativity with GWTC-3}",
    eprint = "2112.06861",
    archivePrefix = "arXiv",
    primaryClass = "gr-qc",
    reportNumber = "LIGO-P2100275",
    doi = "10.1103/PhysRevD.112.084080",
    journal = "Phys. Rev. D",
    volume = "112",
    number = "8",
    pages = "084080",
    year = "2025"
}

@article{Berti:2015itd,
    author = "Berti, Emanuele and others",
    title = "{Testing General Relativity with Present and Future Astrophysical Observations}",
    eprint = "1501.07274",
    archivePrefix = "arXiv",
    primaryClass = "gr-qc",
    doi = "10.1088/0264-9381/32/24/243001",
    journal = "Class. Quant. Grav.",
    volume = "32",
    pages = "243001",
    year = "2015"
}

@article{LIGOScientific:2016aoc,
    author = "Abbott, B. P. and others",
    collaboration = "LIGO Scientific, Virgo",
    title = "{Observation of Gravitational Waves from a Binary Black Hole Merger}",
    eprint = "1602.03837",
    archivePrefix = "arXiv",
    primaryClass = "gr-qc",
    reportNumber = "LIGO-P150914",
    doi = "10.1103/PhysRevLett.116.061102",
    journal = "Phys. Rev. Lett.",
    volume = "116",
    number = "6",
    pages = "061102",
    year = "2016"
}

@article{Saleem:2021iwi,
    author = "Saleem, M. and others",
    title = "{The science case for LIGO-India}",
    eprint = "2105.01716",
    archivePrefix = "arXiv",
    primaryClass = "gr-qc",
    doi = "10.1088/1361-6382/ac3b99",
    journal = "Class. Quant. Grav.",
    volume = "39",
    number = "2",
    pages = "025004",
    year = "2022"
}

@article{ET:2025xjr,
    author = "Abac, Adrian and others",
    collaboration = "ET",
    title = "{The Science of the Einstein Telescope}",
    eprint = "2503.12263",
    archivePrefix = "arXiv",
    primaryClass = "gr-qc",
    reportNumber = "ET-0036C-25",
    doi = "10.1088/1475-7516/2026/03/081",
    journal = "JCAP",
    volume = "03",
    pages = "081",
    year = "2026"
}

@article{LISA:2024hlh,
    author = "Colpi, Monica and others",
    collaboration = "LISA",
    title = "{LISA Definition Study Report}",
    eprint = "2402.07571",
    archivePrefix = "arXiv",
    primaryClass = "astro-ph.CO",
    month = "2",
    year = "2024"
}

@article{Berti:2025hly,
    author = "Berti, Emanuele and others",
    editor = "Berti, Emanuele and Cardoso, Vitor and Carullo, Gregorio",
    title = "{Black hole spectroscopy: from theory to experiment}",
    eprint = "2505.23895",
    archivePrefix = "arXiv",
    primaryClass = "gr-qc",
    reportNumber = "RUP-25-10; YITP-25-64; RIKEN-iTHEMS-Report-25",
    doi = "10.1088/1361-6382/ae59e2",
    journal = "Class. Quant. Grav.",
    volume = "43",
    number = "12",
    pages = "123001",
    year = "2026"
}

@article{DeAmicis:2025xuh,
    author = "De Amicis, Marina and Cannizzaro, Enrico and Carullo, Gregorio and Sberna, Laura",
    title = "{Dynamical quasinormal mode excitation}",
    eprint = "2506.21668",
    archivePrefix = "arXiv",
    primaryClass = "gr-qc",
    doi = "10.1103/bgjv-lvyd",
    journal = "Phys. Rev. D",
    volume = "113",
    number = "2",
    pages = "024048",
    year = "2026"
}

@article{Ma:2026qbq,
    author = "Ma, Sizheng",
    title = "{Prompt Response from Plunging Sources in Schwarzschild Spacetime}",
    eprint = "2604.08680",
    archivePrefix = "arXiv",
    primaryClass = "gr-qc",
    month = "4",
    year = "2026"
}

@article{DeAmicis:2026wqd,
    author = "De Amicis, Marina and Cannizzaro, Enrico and Carullo, Gregorio and Kuntz, Adrien and Sberna, Laura",
    title = "{Dynamical quasinormal mode excitation II: propagation and convergence in Schwarzschild}",
    eprint = "2605.16492",
    archivePrefix = "arXiv",
    primaryClass = "gr-qc",
    month = "5",
    year = "2026"
}

@article{DeAmicis:2024eoy,
    author = "De Amicis, Marina and others",
    title = "{Late-Time Tails in Nonlinear Evolutions of Merging Black Holes}",
    eprint = "2412.06887",
    archivePrefix = "arXiv",
    primaryClass = "gr-qc",
    doi = "10.1103/2brx-xnyr",
    journal = "Phys. Rev. Lett.",
    volume = "135",
    number = "17",
    pages = "171401",
    year = "2025"
}

@article{Ma:2024hzq,
    author = "Ma, Sizheng and Scheel, Mark A. and Moxon, Jordan and Nelli, Kyle C. and Deppe, Nils and Kidder, Lawrence E. and Throwe, William and Vu, Nils L.",
    title = "{Merging black holes with Cauchy-characteristic matching: Computation of late-time tails}",
    eprint = "2412.06906",
    archivePrefix = "arXiv",
    primaryClass = "gr-qc",
    doi = "10.1103/jd26-8q5w",
    journal = "Phys. Rev. D",
    volume = "112",
    number = "2",
    pages = "024003",
    year = "2025"
}

@article{Arnaudo:2026tcy,
    author = "Arnaudo, Paolo and Withers, Benjamin",
    title = "{Bouncing singularities in Schwarzschild: a geometric origin of the QNM convergence region}",
    eprint = "2605.16489",
    archivePrefix = "arXiv",
    primaryClass = "gr-qc",
    month = "5",
    year = "2026"
}

@article{Kuntz:2026crc,
    author = "Kuntz, Adrien",
    title = "{The Start Time of Ringdown}",
    eprint = "2611.05472",
    archivePrefix = "arXiv",
    primaryClass = "gr-qc",
    month = "11",
    year = "2026"
}

@article{Kuntz:2025gdq,
    author = "Kuntz, Adrien",
    title = {{Green function of the P{\"o}schl-Teller potential}},
    eprint = "2510.17954",
    archivePrefix = "arXiv",
    primaryClass = "gr-qc",
    doi = "10.21468/SciPostPhys.20.4.120",
    journal = "SciPost Phys.",
    volume = "20",
    number = "4",
    pages = "120",
    year = "2026"
}

@article{Arnaudo:2025uos,
    author = "Arnaudo, Paolo and Carballo, Javier and Withers, Benjamin",
    title = "{Beyond quasinormal modes: A complete mode decomposition of black hole perturbations}",
    eprint = "2510.18956",
    archivePrefix = "arXiv",
    primaryClass = "gr-qc",
    doi = "10.1103/1bcl-q79x",
    journal = "Phys. Rev. D",
    volume = "114",
    number = "2",
    pages = "024025",
    year = "2026"
}

@article{Andersson:1996cm,
    author = "Andersson, Nils",
    title = "{Evolving test fields in a black hole geometry}",
    eprint = "gr-qc/9607064",
    archivePrefix = "arXiv",
    reportNumber = "WUGRAV-96-6, PREPRINT-NO-WUGRAV-96-6",
    doi = "10.1103/PhysRevD.55.468",
    journal = "Phys. Rev. D",
    volume = "55",
    pages = "468--479",
    year = "1997"
}

@article{Leaver:1985ax,
    author = "Leaver, E. W.",
    title = "{An Analytic representation for the quasi normal modes of Kerr black holes}",
    doi = "10.1098/rspa.1985.0119",
    journal = "Proc. Roy. Soc. Lond. A",
    volume = "402",
    pages = "285--298",
    year = "1985"
}

@article{Price:1971fb,
    author = "Price, Richard H.",
    title = "{Nonspherical perturbations of relativistic gravitational collapse. 1. Scalar and gravitational perturbations}",
    doi = "10.1103/PhysRevD.5.2419",
    journal = "Phys. Rev. D",
    volume = "5",
    pages = "2419--2438",
    year = "1972"
}

@article{Price:1972pw,
    author = "Price, Richard H.",
    title = "{Nonspherical Perturbations of Relativistic Gravitational Collapse. II. Integer-Spin, Zero-Rest-Mass Fields}",
    doi = "10.1103/PhysRevD.5.2439",
    journal = "Phys. Rev. D",
    volume = "5",
    pages = "2439--2454",
    year = "1972"
}

@article{Chavda:2024awq,
    author = "Chavda, Ameya and Lagos, Macarena and Hui, Lam",
    title = "{The impact of initial conditions on quasi-normal modes}",
    eprint = "2412.03435",
    archivePrefix = "arXiv",
    primaryClass = "gr-qc",
    doi = "10.1088/1475-7516/2025/07/084",
    journal = "JCAP",
    volume = "07",
    pages = "084",
    year = "2025"
}

@article{LIGOScientific:2014pky,
    author = "Aasi, J. and others",
    collaboration = "LIGO Scientific",
    title = "{Advanced LIGO}",
    eprint = "1411.4547",
    archivePrefix = "arXiv",
    primaryClass = "gr-qc",
    doi = "10.1088/0264-9381/32/7/074001",
    journal = "Class. Quant. Grav.",
    volume = "32",
    number = "7",
    pages = "074001",
    year = "2015"
}

@article{VIRGO:2014yos,
    author = "Acernese, F. and others",
    collaboration = "VIRGO",
    title = "{Advanced Virgo: a second-generation interferometric gravitational wave detector}",
    eprint = "1408.3978",
    archivePrefix = "arXiv",
    primaryClass = "gr-qc",
    doi = "10.1088/0264-9381/32/2/024001",
    journal = "Class. Quant. Grav.",
    volume = "32",
    number = "2",
    pages = "024001",
    year = "2015"
}

@article{KAGRA:2020tym,
    author = "Akutsu, T. and others",
    collaboration = "KAGRA",
    title = "{Overview of KAGRA: Detector design and construction history}",
    eprint = "2005.05574",
    archivePrefix = "arXiv",
    primaryClass = "physics.ins-det",
    doi = "10.1093/ptep/ptaa125",
    journal = "PTEP",
    volume = "2021",
    number = "5",
    pages = "05A101",
    year = "2021"
}

@article{KAGRA:2021vkt,
    author = "Abbott, R. and others",
    collaboration = "KAGRA, VIRGO, LIGO Scientific",
    title = "{GWTC-3: Compact Binary Coalescences Observed by LIGO and Virgo during the Second Part of the Third Observing Run}",
    eprint = "2111.03606",
    archivePrefix = "arXiv",
    primaryClass = "gr-qc",
    reportNumber = "LIGO-P2000318",
    doi = "10.1103/PhysRevX.13.041039",
    journal = "Phys. Rev. X",
    volume = "13",
    number = "4",
    pages = "041039",
    year = "2023"
}

@article{Pandey:2024mlo,
    author = "Pandey, Shiksha and Gupta, Ish and Chandra, Koustav and Sathyaprakash, Bangalore S.",
    title = "{The Critical Role of LIGO-India in the Era of Next-generation Observatories}",
    eprint = "2411.10349",
    archivePrefix = "arXiv",
    primaryClass = "gr-qc",
    doi = "10.3847/2041-8213/add15f",
    journal = "Astrophys. J. Lett.",
    volume = "985",
    number = "1",
    pages = "L17",
    year = "2025"
}

@article{LIGOScientific:2025rsn,
    author = "Abac, A. G. and others",
    collaboration = "LIGO Scientific, VIRGO, KAGRA",
    title = "{GW231123: A Binary Black Hole Merger with Total Mass 190{\textendash}265 M$_{⊙}$}",
    eprint = "2507.08219",
    archivePrefix = "arXiv",
    primaryClass = "astro-ph.HE",
    reportNumber = "DCC: P2500026-v6, DCC: P2500026-v8",
    doi = "10.3847/2041-8213/ae0c9c",
    journal = "Astrophys. J. Lett.",
    volume = "993",
    number = "1",
    pages = "L25",
    year = "2025"
}

@article{LIGOScientific:2025rid,
    author = "Abac, A. G. and others",
    collaboration = "LIGO Scientific, Virgo, KAGRA",
    title = "{GW250114: Testing Hawking{\textquoteright}s Area Law and the Kerr Nature of Black Holes}",
    eprint = "2509.08054",
    archivePrefix = "arXiv",
    primaryClass = "gr-qc",
    reportNumber = "LIGO-P2500421",
    doi = "10.1103/kw5g-d732",
    journal = "Phys. Rev. Lett.",
    volume = "135",
    number = "11",
    pages = "111403",
    year = "2025"
}

@article{LIGOScientific:2025brd,
    author = "Abac, A. G. and others",
    collaboration = "LIGO Scientific, Virgo, KAGRA",
    title = "{GW241011 and GW241110: Exploring Binary Formation and Fundamental Physics with Asymmetric, High-spin Black Hole Coalescences}",
    eprint = "2510.26931",
    archivePrefix = "arXiv",
    primaryClass = "astro-ph.HE",
    reportNumber = "LIGO-P2500402",
    doi = "10.3847/2041-8213/ae0d54",
    journal = "Astrophys. J. Lett.",
    volume = "993",
    number = "1",
    pages = "L21",
    year = "2025"
}

@article{Pretorius:2005gq,
    author = "Pretorius, Frans",
    title = "{Evolution of binary black hole spacetimes}",
    eprint = "gr-qc/0507014",
    archivePrefix = "arXiv",
    doi = "10.1103/PhysRevLett.95.121101",
    journal = "Phys. Rev. Lett.",
    volume = "95",
    pages = "121101",
    year = "2005"
}

@article{Buonanno:1998gg,
    author = "Buonanno, A. and Damour, T.",
    title = "{Effective one-body approach to general relativistic two-body dynamics}",
    eprint = "gr-qc/9811091",
    archivePrefix = "arXiv",
    reportNumber = "IHES-P-98-74",
    doi = "10.1103/PhysRevD.59.084006",
    journal = "Phys. Rev. D",
    volume = "59",
    pages = "084006",
    year = "1999"
}

@article{Damour:2009zoi,
    author = "Damour, Thibault and Nagar, Alessandro",
    editor = "Blanchet, Luc and Spallicci, Alessandro and Whiting, Bernard",
    title = "{The Effective One Body description of the Two-Body problem}",
    eprint = "0906.1769",
    archivePrefix = "arXiv",
    primaryClass = "gr-qc",
    doi = "10.1007/978-90-481-3015-3_7",
    journal = "Fundam. Theor. Phys.",
    volume = "162",
    pages = "211--252",
    year = "2011"
}

@article{Pound:2021qin,
    author = "Pound, Adam and Wardell, Barry",
    title = "{Black hole perturbation theory and gravitational self-force}",
    eprint = "2101.04592",
    archivePrefix = "arXiv",
    primaryClass = "gr-qc",
    doi = "10.1007/978-981-15-4702-7\_38-1",
    month = "1",
    year = "2021"
}

@article{London:2014cma,
    author = "London, Lionel and Shoemaker, Deirdre and Healy, James",
    title = "{Modeling ringdown: Beyond the fundamental quasinormal modes}",
    eprint = "1404.3197",
    archivePrefix = "arXiv",
    primaryClass = "gr-qc",
    doi = "10.1103/PhysRevD.90.124032",
    journal = "Phys. Rev. D",
    volume = "90",
    number = "12",
    pages = "124032",
    year = "2014",
    note = "[Erratum: Phys.Rev.D 94, 069902 (2016)]"
}

@article{London:2018gaq,
    author = "London, L. T.",
    title = "{Modeling ringdown. II. Aligned-spin binary black holes, implications for data analysis and fundamental theory}",
    eprint = "1801.08208",
    archivePrefix = "arXiv",
    primaryClass = "gr-qc",
    doi = "10.1103/PhysRevD.102.084052",
    journal = "Phys. Rev. D",
    volume = "102",
    number = "8",
    pages = "084052",
    year = "2020"
}

@article{Baibhav:2023clw,
    author = "Baibhav, Vishal and Cheung, Mark Ho-Yeuk and Berti, Emanuele and Cardoso, Vitor and Carullo, Gregorio and Cotesta, Roberto and Del Pozzo, Walter and Duque, Francisco",
    title = "{Agnostic black hole spectroscopy: Quasinormal mode content of numerical relativity waveforms and limits of validity of linear perturbation theory}",
    eprint = "2302.03050",
    archivePrefix = "arXiv",
    primaryClass = "gr-qc",
    doi = "10.1103/PhysRevD.108.104020",
    journal = "Phys. Rev. D",
    volume = "108",
    number = "10",
    pages = "104020",
    year = "2023"
}

@article{Mitman:2025hgy,
    author = "Mitman, Keefe and others",
    title = "{Probing the ringdown perturbation in binary black hole coalescences with an improved quasinormal mode extraction algorithm}",
    eprint = "2503.09678",
    archivePrefix = "arXiv",
    primaryClass = "gr-qc",
    doi = "10.1103/qq1g-jlnw",
    journal = "Phys. Rev. D",
    volume = "112",
    number = "6",
    pages = "064016",
    year = "2025"
}

@article{Chandrasekhar:1975zza,
    author = "Chandrasekhar, S. and Detweiler, Steven L.",
    title = "{The quasi-normal modes of the Schwarzschild black hole}",
    doi = "10.1098/rspa.1975.0112",
    journal = "Proc. Roy. Soc. Lond. A",
    volume = "344",
    pages = "441--452",
    year = "1975"
}

@article{Berti:2009kk,
    author = "Berti, Emanuele and Cardoso, Vitor and Starinets, Andrei O.",
    title = "{Quasinormal modes of black holes and black branes}",
    eprint = "0905.2975",
    archivePrefix = "arXiv",
    primaryClass = "gr-qc",
    doi = "10.1088/0264-9381/26/16/163001",
    journal = "Class. Quant. Grav.",
    volume = "26",
    pages = "163001",
    year = "2009"
}

@article{Baker:2008mj,
    author = "Baker, John G. and Boggs, William D. and Centrella, Joan and Kelly, Bernard J. and McWilliams, Sean T. and van Meter, James R.",
    title = "{Mergers of non-spinning black-hole binaries: Gravitational radiation characteristics}",
    eprint = "0805.1428",
    archivePrefix = "arXiv",
    primaryClass = "gr-qc",
    doi = "10.1103/PhysRevD.78.044046",
    journal = "Phys. Rev. D",
    volume = "78",
    pages = "044046",
    year = "2008"
}

@article{Damour:2014yha,
    author = "Damour, Thibault and Nagar, Alessandro",
    title = "{A new analytic representation of the ringdown waveform of coalescing spinning black hole binaries}",
    eprint = "1406.0401",
    archivePrefix = "arXiv",
    primaryClass = "gr-qc",
    doi = "10.1103/PhysRevD.90.024054",
    journal = "Phys. Rev. D",
    volume = "90",
    number = "2",
    pages = "024054",
    year = "2014"
}

@article{LIGOScientific:2025slb,
    author = "Abac, A. G. and others",
    collaboration = "LIGO Scientific, VIRGO, KAGRA",
    title = "{GWTC-4.0: Updating the Gravitational-Wave Transient Catalog with Observations from the First Part of the Fourth LIGO-Virgo-KAGRA Observing Run}",
    eprint = "2508.18082",
    archivePrefix = "arXiv",
    primaryClass = "gr-qc",
    reportNumber = "LIGO-P2400386",
    doi = "10.3847/2041-8213/ae2c74",
    journal = "Astrophys. J. Lett.",
    volume = "1004",
    number = "2",
    pages = "L22",
    year = "2026"
}

@article{LIGOScientific:2026wfs,
    author = "Abac, A. G. and others",
    collaboration = "LIGO Scientific, VIRGO, KAGRA",
    title = "{GWTC-5.0: Observations from the Second Part of the Fourth LIGO-Virgo-KAGRA Observing Run and Updates to the Gravitational-Wave Transient Catalog}",
    eprint = "2605.27225",
    archivePrefix = "arXiv",
    primaryClass = "gr-qc",
    reportNumber = "LIGO-P2600152",
    month = "5",
    year = "2026"
}

@article{LIGOScientific:2016lio,
    author = "Abbott, B. P. and others",
    collaboration = "LIGO Scientific, Virgo",
    title = "{Tests of general relativity with GW150914}",
    eprint = "1602.03841",
    archivePrefix = "arXiv",
    primaryClass = "gr-qc",
    reportNumber = "LIGO-P1500213",
    doi = "10.1103/PhysRevLett.116.221101",
    journal = "Phys. Rev. Lett.",
    volume = "116",
    number = "22",
    pages = "221101",
    year = "2016",
    note = "[Erratum: Phys.Rev.Lett. 121, 129902 (2018)]"
}

@article{LIGOScientific:2020tif,
    author = "Abbott, R. and others",
    collaboration = "LIGO Scientific, Virgo",
    title = "{Tests of general relativity with binary black holes from the second LIGO-Virgo gravitational-wave transient catalog}",
    eprint = "2010.14529",
    archivePrefix = "arXiv",
    primaryClass = "gr-qc",
    reportNumber = "LIGO-P2000091",
    doi = "10.1103/PhysRevD.103.122002",
    journal = "Phys. Rev. D",
    volume = "103",
    number = "12",
    pages = "122002",
    year = "2021"
}

@article{LIGOScientific:2025wao,
    author = "Abac, A. G. and others",
    collaboration = "LIGO Scientific, Virgo, KAGRA",
    title = "{Black Hole Spectroscopy and Tests of General Relativity with GW250114}",
    eprint = "2509.08099",
    archivePrefix = "arXiv",
    primaryClass = "gr-qc",
    reportNumber = "LIGO P2500461",
    doi = "10.1103/6c61-fm1n",
    journal = "Phys. Rev. Lett.",
    volume = "136",
    number = "4",
    pages = "041403",
    year = "2026"
}

@article{LIGOScientific:2026wpt,
    author = "Abac, A. G. and others",
    collaboration = "LIGO Scientific, VIRGO, KAGRA",
    title = "{GWTC-4.0: Tests of General Relativity. III. Tests of the Remnants}",
    eprint = "2603.19021",
    archivePrefix = "arXiv",
    primaryClass = "gr-qc",
    reportNumber = "LIGO-P2500067",
    month = "3",
    year = "2026"
}

@article{LIGOScientific:2026oim,
    author = "Abac, A. G. and others",
    collaboration = "LIGO Scientific, VIRGO, KAGRA",
    title = "{GWTC-5.0: Tests of General Relativity}",
    eprint = "2607.19293",
    archivePrefix = "arXiv",
    primaryClass = "gr-qc",
    reportNumber = "LIGO-P2500781",
    month = "7",
    year = "2026"
}

@book{Chandrasekhar:1985kt,
    author = "Chandrasekhar, Subrahmanyan",
    title = "{The mathematical theory of black holes}",
    isbn = "978-0-19-850370-5",
    year = "1985"
}

@article{Zerilli:1970se,
    author = "Zerilli, Frank J.",
    title = "{Effective potential for even parity Regge-Wheeler gravitational perturbation equations}",
    doi = "10.1103/PhysRevLett.24.737",
    journal = "Phys. Rev. Lett.",
    volume = "24",
    pages = "737--738",
    year = "1970"
}

@article{Rosato:2026apq,
    author = "Rosato, Romeo Felice and Crescimbeni, Francesco and Yi, Sophia and Berti, Emanuele and Pani, Paolo",
    title = "{Novel Ringdown Tests of General Relativity with Black Hole Graybody Factors}",
    eprint = "2604.11895",
    archivePrefix = "arXiv",
    primaryClass = "gr-qc",
    doi = "10.1103/37g5-r3k8",
    journal = "Phys. Rev. Lett.",
    volume = "137",
    number = "12",
    pages = "121402",
    year = "2026"
}

@article{Rosato:2025ulx,
    author = "Rosato, Romeo Felice and Yi, Sophia and Berti, Emanuele and Pani, Paolo",
    title = "{Modeling the frequency-domain ringdown amplitude of comparable-mass mergers with greybody factors}",
    eprint = "2512.15877",
    archivePrefix = "arXiv",
    primaryClass = "gr-qc",
    doi = "10.1103/jqgb-mfg1",
    journal = "Phys. Rev. D",
    volume = "113",
    number = "6",
    pages = "064060",
    year = "2026"
}

@article{Oshita:2023cjz,
    author = "Oshita, Naritaka",
    title = "{Greybody factors imprinted on black hole ringdowns: An alternative to superposed quasinormal modes}",
    eprint = "2309.05725",
    archivePrefix = "arXiv",
    primaryClass = "gr-qc",
    reportNumber = "YITP-23-111, RIKEN-iTHEMS-Report-23",
    doi = "10.1103/PhysRevD.109.104028",
    journal = "Phys. Rev. D",
    volume = "109",
    number = "10",
    pages = "104028",
    year = "2024"
}

@article{Okabayashi:2024qbz,
    author = "Okabayashi, Kazumasa and Oshita, Naritaka",
    title = "{Greybody factors imprinted on black hole ringdowns. II. Merging binary black holes}",
    eprint = "2403.17487",
    archivePrefix = "arXiv",
    primaryClass = "gr-qc",
    reportNumber = "YITP-24-35, RIKEN-iTHEMS-Report-24",
    doi = "10.1103/PhysRevD.110.064086",
    journal = "Phys. Rev. D",
    volume = "110",
    number = "6",
    pages = "064086",
    year = "2024"
}

@article{Rosato:2024arw,
    author = "Rosato, Romeo Felice and Destounis, Kyriakos and Pani, Paolo",
    title = "{Ringdown stability: Graybody factors as stable gravitational-wave observables}",
    eprint = "2406.01692",
    archivePrefix = "arXiv",
    primaryClass = "gr-qc",
    doi = "10.1103/PhysRevD.110.L121501",
    journal = "Phys. Rev. D",
    volume = "110",
    number = "12",
    pages = "L121501",
    year = "2024"
}

@article{Rosato:2026tsr,
    author = "Rosato, Romeo Felice and Pani, Paolo",
    title = "{Multichannel ringdown spectroscopy with greybody factors}",
    eprint = "2612.03836",
    archivePrefix = "arXiv",
    primaryClass = "gr-qc",
    month = "12",
    year = "2026"
}

@book{bender1978,
  title={An introduction to mathematical modeling},
  author={Bender, Edward A.},
  year={1978},
  publisher={Wiley-Interscience}
}

\appendixnotoc
\section{MST series coefficients}
\label{app:MST_coefficients}

The coefficients $a_n^\nu$ entering the MST representation are defined as the minimal solution of the three-term recurrence relation \cite{Mano:1996vt}
\begin{equation} \alpha_n^\nu\,a_{n+1}^\nu+\beta_n^\nu\,a_n^\nu+\gamma_n^\nu\,a_{n-1}^\nu=0,\qquad n\in\mathbb{Z}, \label{eq:MST_recurrence} \end{equation}
where
\begin{equation} \begin{split} \alpha_n^\nu=&-\frac{i\bar\omega(n+\nu-1+i\bar\omega)(n+\nu-1-i\bar\omega)(n+\nu+1-i\bar\omega)}{(n+\nu+1)(2n+2\nu+3)}, \\ \beta_n^\nu=&(n+\nu)(n+\nu+1)-\ell(\ell+1)+2\bar\omega^2+\frac{\bar\omega^2(4+\bar\omega^2)}{(n+\nu)(n+\nu+1)}, \\ \gamma_n^\nu=&\frac{i\bar\omega(n+\nu+2+i\bar\omega)(n+\nu+2-i\bar\omega)(n+\nu+i\bar\omega)}{(n+\nu)(2n+2\nu-1)}. \label{eq:MST_recurrence_coefficients} \end{split} \end{equation}
The overall normalization of the sequence is arbitrary and will be fixed throughout this work by
\begin{equation} a_0^\nu=1. \label{eq:MST_a0_normalization} \end{equation}

\section{Branch structure of the Tricomi function}
\label{app:Kummer_decomposition}

The branch structure of the Tricomi function appearing in Eq.~\eqref{eq:MST_up_manifest} can be made explicit by decomposing it in terms of the two Kummer solutions. For $b\notin\mathbb{Z}$, the standard connection formula reads~\cite{NIST:DLMF}
\begin{equation} U(a,b,Z)=\frac{\Gamma(1-b)}{\Gamma(a-b+1)}_1F_1(a;b;Z)+\frac{\Gamma(b-1)}{\Gamma(a)}Z^{1-b}_1F_1(a-b+1;2-b;Z)\,. \label{eq:U_Kummer_connection} \end{equation}
In our case,
\begin{equation} a=n+\nu+1-i\bar\omega\,,\qquad b=2n+2\nu+2\,,\qquad Z=-2iz\,, \label{eq:Kummer_parameters_MST} \end{equation}
and therefore
\begin{equation} \begin{split} \Psi_n^\nu(\bar\omega,z)=&\frac{\Gamma(-2n-2\nu-1)}{\Gamma(-n-\nu-i\bar\omega)}_1F_1\!\left(n+\nu+1-i\bar\omega;2n+2\nu+2;-2iz\right) \\ &+\frac{\Gamma(2n+2\nu+1)}{\Gamma(n+\nu+1-i\bar\omega)}(-2iz)^{-2n-2\nu-1}_1F_1\!\left(-n-\nu-i\bar\omega;-2n-2\nu;-2iz\right)\,. \label{eq:Psi_Kummer_decomposition} \end{split} \end{equation}
The confluent hypergeometric function $_1F_1(a;b;Z)$ is entire in $Z$, whereas the Gamma functions are single-valued meromorphic functions of their arguments. Hence, the only multivalued term is $(-2iz)^{-2n-2\nu-1}$.
\section{MST scattering amplitudes}
\label{app:MST_amplitudes}

We give here the MST matching coefficients entering Eqs.~\eqref{eq:Aout_manifest} and~\eqref{eq:Ain_manifest}. We specialize the general MST expression to the arbitrary matching index $r=0$ (see~\cite{Mano:1996mf} Eq.~(4.2)).

We separate the explicit small frequency dependence of the MST matching coefficients by defining
\begin{equation} 
K_\nu=\bar\omega^{-\nu-1}\mathcal K_\nu\,
\end{equation}
where $K_\nu$ and $K_{-\nu-1}$ are defined in~\cite{Mano:1996mf}.

In the main text we adopt the plane-wave normalization,
\begin{equation} 
u_\omega^{\rm in}\sim A_{\rm in}(\omega)e^{-i\omega r_*}+A_{\rm out}(\omega)e^{+i\omega r_*},\qquad r_*\rightarrow+\infty\,, 
\end{equation}
differently from Ref.~\cite{Mano:1996mf} that expresses the coefficients with respect to Coulomb waves. Since however
\begin{equation}
e^{\pm i\omega r_*}\sim e^{\pm iz}z^{\pm i\bar\omega} \bar\omega^{\mp i\bar\omega}\,,
\end{equation}
the two conventions are related by
\begin{equation}
A_{\rm out}=e^{\pi\bar\omega/2}(i\bar\omega)^{i\bar\omega}A_{\rm out}^{\rm C}\,,\qquad A_{\rm in}=e^{\pi\bar\omega/2}(-i\bar\omega)^{-i\bar\omega}A_{\rm in}^{\rm C}\,,
\end{equation}
where the explicit expressions for  $A_{\rm in/out}^{\rm C}$ are given in Ref.~\cite{Mano:1996mf}.

\section{Definition of W($\bar r$) and V($\bar r$)}\label{app:higherorders}

From Eqs.~\eqref{eq:h_order2} and~\eqref{eq:local_hierarchy}, the function $W(\bar r)$ is defined by
\begin{equation}
    \mathcal{L}_0 W(\bar r)  = -\frac{\bar r^4}{\bar r-1}Q(\bar r)\,.
    \label{eq:eq_W}
\end{equation}
Two independent solutions of the homogeneous equation $\mathcal{L}_0 y=0$ are $P(\bar r)=\bar r^3$ and $Q(\bar r)$, with Wronskian
\begin{equation}
    P Q'-P'Q=-\frac{\bar r}{\bar r-1}\,.
\end{equation}
Then, a particular solution of Eq.~\eqref{eq:eq_W} can be found by variation of parameters, i.e. with the formula
\begin{equation}
    W_{\rm part}(\bar r)=-P(\bar r) \int_{a}^{\bar r} dx\,\frac{x\,Q(x)^2}{x-1}+  Q(\bar r) \int_{b}^{\bar r}dx\, \frac{x^4 Q(x)}{x-1}\,,
\label{eq:W_quadrature}
\end{equation}
We have $W(\bar r)=W_{\rm part}(\bar r)$ up to the addition of homogeneous solutions, which is equivalent to changing the integration constants in the equation above (i.e. moving $a$ and $b$). 
The parameter $a$ is fixed such that $W(r)$ is regular in the limit $r\rightarrow\infty$, while an additional term proportional to $Q$ (i.e. a change in $b$) can be absorbed into the integration constant $c_2$ appearing in $h_2$. 
Performing the integrals in Eq.~\eqref{eq:W_quadrature} explicitly gives
\begin{equation}
\begin{split}
W(\bar r)=\left(-\bar{r}^2-\frac{\bar{r}}{2}-\frac{1}{4 \bar{r}}-\bar{r}^3\log \left(\bar{r}-1\right)+\bar{r}^3 \log \left(\bar{r}\right)-\frac{1}{3}\right)
   \left(-\text{Li}_2\left(\frac{1}{\bar{r}}\right)-\frac{1}{2} \log ^2\left(1-\frac{1}{\bar{r}}\right)+\frac{107}{210} \log \left(\bar{r}-1\right)\right)\\+\bar{r}^3
   \left(2 \left(\text{Li}_3\left(-\frac{1}{\bar{r}-1}\right)+\text{Li}_3\left(\frac{1}{\bar{r}}\right)\right)+\text{Li}_2\left(\frac{1}{\bar{r}}\right)
   \left(\frac{107}{105}-2 \log \left(1-\frac{1}{\bar{r}}\right)\right)+\frac{\bar{r}}{14}+\frac{164}{315 \bar{r}}+\frac{181}{630 \bar{r}^2}+\frac{103}{840
   \bar{r}^3}\right.\\\left.-\frac{2}{3} \log ^3\left(1-\frac{1}{\bar{r}}\right)+\frac{107}{210} \log ^2\left(1-\frac{1}{\bar{r}}\right)+\left(\frac{\bar{r}^2}{14}+\frac{13
   \bar{r}}{42}+\frac{3}{4 \bar{r}}+\frac{11}{24 \bar{r}^2}+\frac{1}{4 \bar{r}^3}+\frac{49}{36}\right) \log \left(1-\frac{1}{\bar{r}}\right)+\frac{29}{84}\right)\,,
\end{split}
\label{eq:W_def}
\end{equation}
where $\text{Li}_n(z)$ denotes the polylogarithm function of integer order $n$, defined by
\begin{equation}
\text{Li}_n(z)=\frac{z}{(n-1)!}\int_0^1\frac{\bigl(-\log t\bigr)^{n-1}}{1-zt}\,\d t\,.
\end{equation}

The function $V(\bar r)$ entering the next order in the expansion is defined by
\begin{equation}
\mathcal L_0V(\bar r)=-\frac{\bar r^4}{\bar r-1}W(\bar r)\,,
\label{eq:V_equation}
\end{equation}
and can be found analogously to $W$. The coefficient of the growing homogeneous solution $P(\bar r)$ is again fixed by requiring the absence of a $\bar r^3$ growing branch at infinity. The remaining freedom to add a multiple of $Q(\bar r)$ is fixed by the matching convention adopted in Sec.~\ref{subsec:matching}. With this prescription, $V(\bar r)$ can be expressed as
\begin{equation}
\begin{split}
V(\bar r)=&-\frac{\bar r^6}{504}-\frac{59 \bar r^5}{3024}-\frac{8143 \bar r^4}{123480}-\frac{107 \pi ^4 \bar r^3}{9450}-\frac{262673 \bar r^3}{4445280}-\frac{\pi ^4 \bar r^2}{90}+\frac{387869
   \bar r^2}{55566000}-\frac{\pi ^4 \bar r}{180}+\frac{69653 \bar r}{3472875}-\frac{\pi ^4}{360 \bar r}\\&-4 \bar r^3 \zeta (5)+\left(-\frac{214 \bar r^{10}}{735}-\frac{197 \bar r^9}{315}-\frac{464 \bar r^8}{525}-\frac{41 \bar r^7}{35}-\frac{164 \bar r^6}{105}-\frac{211 \bar r^5}{105}-\frac{317 \bar r^4}{105}+\frac{11449
   \bar r^3}{22050}\right) \zeta (3)\\&-\frac{\pi ^4}{270}+\frac{709057}{37044000}-2 \bar r^3 \left(H\left(2,1,2;\frac{1}{\bar r}\right)+ H\left(2,2,1;\frac{1}{\bar r}\right)+ H\left(1,1,1,2;\frac{1}{\bar r}\right)+H\left(1,1,2,1;\frac{1}{\bar r}\right)\right)\\& \left(\frac{2 \bar r^{10}}{7}+\frac{\bar r^9}{3}+\frac{2 \bar r^8}{5}+\frac{\bar r^7}{2}+\frac{2 \bar r^6}{3}+\bar r^5+2 \bar r^4+\frac{107 \bar r^3}{105}\right) H\left(1,2,1;\frac{1}{\bar r}\right)-\left(\bar r^3 \log \left(\frac{\bar r-1}{\bar r}\right)+\bar r^2+\frac{\bar r}{2}\right.\\&\left.+\frac{1}{4 \bar r}+\frac{1}{3}\right) H\left(2,2;\frac{1}{\bar r}\right)+\left(\frac{2 \bar r^{10}}{7}+\frac{\bar r^9}{3}+\frac{2
   \bar r^8}{5}+\frac{\bar r^7}{2}+\frac{2 \bar r^6}{3}+\bar r^5+2 \bar r^4-\bar r^3 \log \left(\frac{\bar r-1}{\bar r}\right)-\bar r^2-\frac{\bar r}{2}\right.\\&\left.-\frac{1}{4 \bar r}-\frac{1}{3}\right)
   H\left(1,1,2;\frac{1}{\bar r}\right)+\left[\left(\frac{\bar r^{10}}{7}+\frac{\bar r^9}{6}+\frac{\bar r^8}{5}+\frac{\bar r^7}{4}+\frac{\bar r^6}{3}+\frac{\bar r^5}{2}+\bar r^4+\frac{107 \bar r^3}{210}\right)\log \left(\frac{\bar r-1}{\bar r}\right)\right.\\&\left.-\frac{107 \bar r^{10}}{735}-\frac{197 \bar r^9}{630}-\frac{232 \bar r^8}{525}-\frac{41 \bar r^7}{70}-\frac{82 \bar r^6}{105}-\frac{14 \bar r^5}{15}-\frac{6 \bar r^4}{5}+\frac{27641 \bar r^3}{14700}+\frac{529
   \bar r^2}{420}+\frac{599 \bar r}{840}+\frac{107}{840 \bar r}\right.\\&\left.+\frac{529}{1260}\right] H\left(1,2;\frac{1}{\bar r}\right)-\frac{1}{120} \bar r^3 \log ^5\left(\frac{\bar r-1}{\bar r}\right)+\left(-\frac{\bar r^2}{24}-\frac{\bar r}{48}-\frac{1}{96 \bar r}-\frac{1}{72}\right) \log
   ^4\left(\frac{\bar r-1}{\bar r}\right)+\left(-\frac{11449 \bar r^2}{88200}\right.\\&\left.-\frac{11449 \bar r}{176400}-\frac{11449}{352800 \bar r}-\frac{11449}{264600}\right) \log ^2(\bar r) +\log ^3\left(\frac{\bar r-1}{\bar r}\right) \left(-\frac{\bar r^5}{84}-\frac{13 \bar r^4}{252}-\frac{49 \bar r^3}{216}-\frac{101 \bar r^2}{2520}+\left(-\frac{107
   \bar r^3}{1260}\right.\right.\\&\left.\left.-\frac{\bar r^2}{6}-\frac{\bar r}{12}-\frac{1}{24 \bar r}-\frac{1}{18}\right) \log (\bar r)-\frac{19 \bar r}{560}+\frac{107}{5040 \bar r}-\frac{101}{7560}\right)+\log ^2\left(\frac{\bar r-1}{\bar r}\right) \left(-\frac{\bar r^4}{28}-\frac{29 \bar r^3}{168}-\frac{82 \bar r^2}{315}\right.\\&\left.+\left(\frac{107 \bar r^{10}}{735}+\frac{197
   \bar r^9}{630}+\frac{232 \bar r^8}{525}+\frac{41 \bar r^7}{70}+\frac{82 \bar r^6}{105}+\frac{211 \bar r^5}{210}+\frac{317 \bar r^4}{210}-\frac{11449 \bar r^3}{44100}+\frac{107 \bar r^2}{420}+\frac{107
   \bar r}{840}\right.\right.\\&\left.\left.+\frac{107}{1680 \bar r}+\frac{107}{1260}\right) \log (\bar r)-\frac{181 \bar r}{1260}-\frac{103}{1680}-\frac{107}{210} \bar r^3 \log ^2(\bar r)\right)+\left(\frac{107 \bar r^4}{2940}+\frac{107 \bar r^3 \zeta (3)}{105}+\frac{3103 \bar r^3}{17640}\right.\\&\left.+\frac{253829 \bar r^2}{3087000}+\frac{1016147 \bar r}{18522000}-\frac{1695233}{37044000
   \bar r}+\frac{81149}{55566000}\right) \log (\bar r)+\log \left(\frac{\bar r-1}{\bar r}\right) \left(-\frac{\bar r^7}{504}-\frac{\bar r^6}{54}-\frac{2651 \bar r^5}{20580}\right.\\&\left.-\frac{8825 \bar r^4}{24696}-\frac{\pi
   ^4 \bar r^3}{90}-\frac{211 \bar r^3}{4536}-\frac{11449 \bar r^3 \log ^2(\bar r)}{88200}-\frac{54893 \bar r^2}{1543500}+\left(\frac{107 \bar r^5}{2940}+\frac{1391 \bar r^4}{8820}+\frac{787907
   \bar r^3}{1543500}\right.\right.\\&\left.\left.+\frac{10807 \bar r^2}{88200}+\frac{2033 \bar r}{19600}-\frac{11449}{176400 \bar r}+\frac{10807}{264600}\right) \log (\bar r)+\frac{1809659
   \bar r}{37044000}-\frac{1695233}{37044000 \bar r}+\frac{230474}{3472875}\right)+\left(-\frac{107 \bar r^5}{1470}\right.\\&\left.-\frac{853 \bar r^4}{2205}-\frac{2108689 \bar r^3}{1543500}-\frac{1256 \bar r^2}{1225}+\left(\frac{11449 \bar r^3}{22050}+\frac{107 \bar r^2}{210}+\frac{107
   \bar r}{420}+\frac{107}{840 \bar r}+\frac{107}{630}\right) \log (\bar r)-\frac{9181 \bar r}{14700}\right.\\&\left.+\frac{11449}{176400 \bar r}-\frac{76957}{264600}-\log \left(\frac{\bar r-1}{\bar r}\right) \left(\frac{107 \bar r^{10}}{735}+\frac{197 \bar r^9}{630}+\frac{232 \bar r^8}{525}+\frac{41 \bar r^7}{70}+\frac{82 \bar r^6}{105}+\frac{211 \bar r^5}{210}+\frac{317
   \bar r^4}{210}\right.\right.\\&\left.\left.-\frac{11449 \bar r^3}{44100}-\frac{107}{210} \bar r^3 \log (\bar r)\right)\right)\text{Li}_2\left(\frac{1}{\bar r}\right)+ \left[\left(\frac{107 \bar r^3}{210}+\frac{\bar r^2}{2}+\frac{\bar r}{4}+\frac{1}{8
   \bar r}+\frac{1}{6}\right) \log ^2\left(\frac{\bar r-1}{\bar r}\right)+\left(-\frac{214 \bar r^{10}}{735}\right.\right.\\&\left.\left.-\frac{197 \bar r^9}{315}-\frac{464 \bar r^8}{525}-\frac{41 \bar r^7}{35}-\frac{164
   \bar r^6}{105}-\frac{211 \bar r^5}{105}-\frac{317 \bar r^4}{105}+\frac{11449 \bar r^3}{22050}+\frac{107}{105} \bar r^3 \log (\bar r)\right) \log \left(\frac{\bar r-1}{\bar r}\right)\right.\\&\left.-\frac{1}{6} \bar r^3 \log ^3\left(\frac{\bar r-1}{\bar r}\right)\right]\text{Li}_2\left(\frac{\bar r-1}{\bar r}\right) +\left(\frac{11449 \bar r^3}{11025}+\frac{107}{105} \bar r^3 \log \left(\frac{\bar r-1}{\bar r}\right)+\frac{107 \bar r^2}{105}+\frac{107 \bar r}{210}+\frac{107}{420
   \bar r}\right.\\&\left.+\frac{107}{315}\right)\text{Li}_3\left(\frac{1}{\bar r}\right) +\left(\frac{214 \bar r^{10}}{735}+\frac{197 \bar r^9}{315}+\frac{464 \bar r^8}{525}+\frac{41 \bar r^7}{35}+\frac{164 \bar r^6}{105}+\frac{211
   \bar r^5}{105}+\frac{317 \bar r^4}{105}-\frac{11449 \bar r^3}{22050}\right.\\&\left.+\bar r^3 \log ^2\left(\frac{\bar r-1}{\bar r}\right)-\frac{107}{105} \bar r^3 \log (\bar r)+\left(-\frac{107
   \bar r^3}{105}-\bar r^2-\frac{\bar r}{2}-\frac{1}{4 \bar r}-\frac{1}{3}\right) \log \left(\frac{\bar r-1}{\bar r}\right)\right)\text{Li}_3\left(\frac{\bar r-1}{\bar r}\right) \\& \left(\frac{107 \bar r^3}{105}-3 \bar r^3 \log \left(\frac{\bar r-1}{\bar r}\right)+\bar r^2+\frac{\bar r}{2}+\frac{1}{4 \bar r}+\frac{1}{3}\right)\text{Li}_4\left(\frac{\bar r-1}{\bar r}\right) +4 \bar r^3 \text{Li}_5\left(\frac{\bar r-1}{\bar r}\right)+\frac{214}{105} \bar r^3 S_{2,2}\left(\frac{1}{\bar r}\right)\,,
\end{split}
\label{eq:V_explicit}
\end{equation}
where we denote by $H(a_1,\ldots,a_k;z)$ the harmonic polylogarithms,
\begin{equation}
H(a_1,\ldots,a_k;z)=\int_0^z dt\,f_{a_1}(t)\,H(a_2,\ldots,a_k;t)\,,
\end{equation}
with $H(\emptyset;z)=1$, $f_0(t)=1/t$, and $f_1(t)=1/(1-t)$. We adopt the compressed-index notation, in which an index $n>1$ denotes $n-1$ zeros followed by $1$. Finally, $S_{2,2}(z)$ denotes the Nielsen generalized polylogarithm,
\begin{equation}
S_{2,2}(z)=-\frac{1}{2}\int_0^1\frac{dt}{t}\,\log t\,\log^2(1-zt)\,.
\end{equation}

For reference, the large $\bar r$ behavior employed in the matching begins as
\begin{equation}
\begin{split}
V(\bar r)=&\frac{\bar{r}^2}{120}+\frac{7 \bar{r}}{240}+\frac{587197}{5292000}+\frac{107 \log \left(\bar{r}\right)}{6300}+\frac{31271}{126000 \bar{r}}+\frac{107 \log \left(\bar{r}\right)}{1800 \bar{r}}+\frac{3019625633}{4862025000 \bar{r}^2}+\frac{15349157 \log
   \left(\bar{r}\right)}{61740000 \bar{r}^2}\\&+\frac{11449 \log ^2\left(\bar{r}\right)}{441000 \bar{r}^2}+\frac{25481465239}{93350880000
   \bar{r}^3}+\frac{33750389 \log \left(\bar{r}\right)}{222264000 \bar{r}^3}+\frac{11449 \log ^2\left(\bar{r}\right)}{529200
   \bar{r}^3}+\frac{966205982519}{7188017760000 \bar{r}^4}\\&+\frac{13242277 \log \left(\bar{r}\right)}{129654000
   \bar{r}^4}+\frac{11449 \log ^2\left(\bar{r}\right)}{617400 \bar{r}^4}+\mathcal{O}\left({1 \over \bar r^5}\right)\,.
\end{split}
\label{eq:V_asymptotics}
\end{equation}

\section{Matching coefficients of the local expansion}
\label{app:higher_order_matching}

In this Appendix we report the matching coefficients required for the higher-order radial solutions discussed in Sec.~\ref{subsec:higher_orders}. As for the lower orders, they are obtained by expanding the MST solution at small frequency and matching its overlap expansion to the large $\bar r$ behavior of the local solution.

Using the same radial normalization adopted in the main text and in App.~\ref{app:higherorders}, the next three coefficients are
\begin{equation}
c_3=i\left\{\frac{5}{2}\left[\log(i\bar\omega)+c_E\right]^3-\frac{107}{14}\left[\log(i\bar\omega)+c_E\right]^2+\left(\frac{498157}{11760}-\frac{5\pi^2}{4}\right)\left[\log(i\bar\omega)+c_E\right]-\frac{107\pi^2}{84}+5\zeta(3)+\frac{145}{216}\right\}.
\label{eq:c3_matching}
\end{equation}
\begin{equation}
\begin{split}
c_4=&-\frac{5}{8}\left[\log(i\bar\omega)+c_E\right]^4+\frac{107}{28}\left[\log(i\bar\omega)+c_E\right]^3+\left(\frac{5\pi^2}{8}-\frac{543953}{23520}\right)\left[\log(i\bar\omega)+c_E\right]^2\\&\qquad\quad\qquad+\left(\frac{19227443}{1058400}+\frac{107\pi^2}{168}-5\zeta(3)\right)\left[\log(i\bar\omega)+c_E\right]-\frac{107 \zeta (3)}{14}-\frac{60083848453}{2074464000}+\frac{360769 \pi ^2}{141120}-\frac{\pi ^4}{96}\,.
\end{split}
\label{eq:c4_matching}
\end{equation}
\begin{equation}
\begin{split}
c_5=&i\Bigg\{-\frac{1}{8}\left[\log(i\bar\omega)+c_E\right]^5+\frac{107}{84}\left[\log(i\bar\omega)+c_E\right]^4+\left(\frac{5\pi^2}{24}-\frac{127109}{14112}\right)\left[\log(i\bar\omega)+c_E\right]^3\\&+\left(\frac{19582693}{1058400}-\frac{5 \zeta (3)}{2}\right)\left[\log(i\bar\omega)+c_E\right]^2-\left(\frac{107 \zeta (3)}{21}+\frac{178122887359}{6223392000}-\frac{269177 \pi ^2}{141120}+\frac{\pi ^4}{96}\right)\left[\log(i\bar\omega)+c_E\right]\\&\hspace{3 cm}-\frac{127109 \zeta (3)}{7056}+\frac{5 \pi ^2 \zeta (3)}{12}-3 \zeta (5)-\frac{13063667}{7620480}+\frac{20293193 \pi ^2}{6350400}-\frac{107 \pi ^4}{5040}\Bigg\}.
\end{split}
\label{eq:c5_matching}
\end{equation}
Together with Eqs.~\eqref{eq:h_order3}--\eqref{eq:h_order5}, these coefficients determine the $Q$-type local solution through $\mathcal O(\bar\omega^5)$ while retaining the exact radial dependence.

\section{Higher-order MST scattering amplitude}
\label{app:MST_higher_orders}

Introducing
\begin{equation}
L_+=\log(i\bar\omega)+\log(-i\bar\omega)+2c_E,\qquad L_-= \log(i\bar\omega)-\log(-i\bar\omega)\,,
\label{eq:Lpm_def}
\end{equation}
the low-frequency expansion of the MST reflection amplitude at the orders considered in Sec.~\ref{subsec:higher_orders} reads
\begin{equation}
\begin{split}
\frac{A_{\rm out}}{A_{\rm in}}=&-1-i\bar\omega L_+ +\bar\omega^2\left[\frac{1}{2}L_+^2-\frac{107}{210}L_-\right]+i\bar\omega^3\left[\frac{1}{6}L_+^3-\frac{107}{210}L_+L_- -\frac{107\pi^2}{630}+\frac{2\zeta(3)}{3}+\frac{29}{324}\right]\\
&+\bar\omega^4\left[-\frac{1}{24}L_+^4+\frac{107}{420}L_+^2L_- -\frac{11449}{88200}L_-^2+\left(\frac{107\pi^2}{630}-\frac{2\zeta(3)}{3}-\frac{29}{324}\right)L_+-\frac{1695233}{9261000}L_-\right]\\
&+i\bar\omega^5\left[-\frac{1}{120}L_+^5+\frac{107}{1260}L_+^3L_- -\frac{11449}{88200}L_+L_-^2+\left(\frac{107\pi^2}{1260}-\frac{\zeta(3)}{3}-\frac{29}{648}\right)L_+^2\right.\\
&\qquad\qquad\left.+\left(-\frac{11449\pi^2}{132300}+\frac{107\zeta(3)}{315}+\frac{3103}{68040}\right)L_- -\frac{1695233}{9261000}L_+L_-\frac{107\pi^4}{9450}-\frac{1695233\pi^2}{27783000}\right.\\
&\left.\qquad\qquad\qquad\qquad-\frac{11449\zeta(3)}{22050}-\frac{2\zeta(5)}{5}+\frac{25609}{1058400}\right]+\mathcal O\left(\bar\omega^6\log^6\bar\omega\right).
\end{split}
\label{eq:AoutAin_higher}
\end{equation}
Using the higher-order matching coefficients and including the homogeneous contributions fixed by the asymptotic matching, one can check that the following relation is satisfied
\begin{equation}
\frac{A_{\rm out}}{A_{\rm in}}u_\omega^{\rm up}=-u_\omega^{\rm down}+\frac{2i}{15}\bar\omega^3 P(\bar r)+\mathcal O\left(\bar\omega^4\log^6\bar\omega\right)\,.
\label{eq:up_down_relation}
\end{equation}
As expected all dependence on $\log(-i\bar\omega)$ cancels through the order considered here.

\section{Coefficients of the higher-order Green's function}
\label{app:GF_higher_coefficients}

The radial coefficients entering Eqs.~\eqref{eq:G1_higher} and~\eqref{eq:G2_higher} are collected here. For the first Green's function contribution, at order $\bar\omega^0$ we find
\begin{align}
c_{03}^{(+)}=&\frac{5}{2}Q\,,\\
c_{02}^{(+)}=&Q\left(\frac{15}{2}\bar r_*-\frac{107}{14}\right)\,,\\
c_{01}^{(+)}=&Q\left[\frac{15}{2}\bar r_*^2-\frac{107}{14}\bar r_*+\frac{498157}{11760}-\frac{5\pi^2}{4}\right]-15W\,\\
c_{00}^{(+)}=&Q\left[\frac{5}{2}\bar r_*^3+\left(\frac{498157}{11760}-\frac{5\pi^2}{4}\right)\bar r_*-\frac{107\pi^2}{84}+5\zeta(3)+\frac{145}{216}\right]-15\bar r_*W\,.
\end{align}

At order $\bar\omega^1$,
\begin{align}
c_{14}^{(+)}=&\frac{5}{8}Q\,\\
c_{13}^{(+)}=&Q\left(\frac{5}{2}\bar r_*-\frac{107}{28}\right)\,\\
c_{12}^{(+)}=&Q\left[\frac{15}{4}\bar r_*^2-\frac{107}{14}\bar r_*+\frac{543953}{23520}-\frac{5\pi^2}{8}\right]-\frac{15}{2}W\,\\
c_{11}^{(+)}=&Q\left[\frac{5}{2}\bar r_*^3-\frac{107}{28}\bar r_*^2+\left(\frac{498157}{11760}-\frac{5\pi^2}{4}\right)\bar r_*-\frac{19227443}{1058400}-\frac{107\pi^2}{168}+5\zeta(3)\right]+\left(-15\bar r_*+\frac{107}{14}\right)W\,\\
c_{10}^{(+)}=&Q\left[\frac{5}{8}\bar r_*^4+\left(\frac{498157}{23520}-\frac{5\pi^2}{8}\right)\bar r_*^2+\left(-\frac{107\pi^2}{84}+5\zeta(3)+\frac{145}{216}\right)\bar r_*+\frac{107\zeta(3)}{14}+\frac{60083848453}{2074464000}\right.\notag\\&\left.-\frac{360769\pi^2}{141120}+\frac{\pi^4}{96}\right]+\left[-\frac{15}{2}\bar r_*^2-\frac{498157}{11760}+\frac{5\pi^2}{4}\right]W+15V\,.
\end{align}

Finally, at order $\bar\omega^2$,
\begin{align}
c_{25}^{(+)}=&-\frac{1}{8}Q\,\\
c_{24}^{(+)}=&Q\left(-\frac{5}{8}\bar r_*+\frac{107}{84}\right)\,\\
c_{23}^{(+)}=&Q\left[-\frac{5}{4}\bar r_*^2+\frac{107}{28}\bar r_*+\frac{5\pi^2}{24}-\frac{127109}{14112}\right]+\frac{5}{2}W\,\\
c_{22}^{(+)}=&Q\left[-\frac{5}{4}\bar r_*^3+\frac{107}{28}\bar r_*^2+\left(\frac{5\pi^2}{8}-\frac{543953}{23520}\right)\bar r_*+\frac{19582693}{1058400}-\frac{5}{2}\zeta(3)\right]+\left(\frac{15}{2}\bar r_*-\frac{107}{14}\right)W\,\\
c_{21}^{(+)}=&Q\left[-\frac{5}{8}\bar r_*^4+\frac{107}{84}\bar r_*^3+\left(-\frac{498157}{23520}+\frac{5\pi^2}{8}\right)\bar r_*^2+\left(\frac{19227443}{1058400}+\frac{107\pi^2}{168}-5\zeta(3)\right)\bar r_*\notag\right.\\&\left.-\frac{107\zeta(3)}{21}-\frac{178122887359}{6223392000}+\frac{269177\pi^2}{141120}-\frac{\pi^4}{96}\right]+\left[\frac{15}{2}\bar r_*^2-\frac{107}{14}\bar r_*+\frac{498157}{11760}-\frac{5\pi^2}{4}\right]W-15V\,\\
c_{20}^{(+)}=&Q\left[-\frac{1}{8}\bar r_*^5+\left(-\frac{498157}{70560}+\frac{5\pi^2}{24}\right)\bar r_*^3+\left(\frac{107\pi^2}{168}-\frac{5}{2}\zeta(3)-\frac{145}{432}\right)\bar r_*^2+\left(-\frac{107\zeta(3)}{14}-\frac{60083848453}{2074464000}\right.\right.\notag\\&\left.\left.+\frac{360769\pi^2}{141120}-\frac{\pi^4}{96}\right)\bar r_*-\frac{127109\zeta(3)}{7056}+\frac{5\pi^2\zeta(3)}{12}-3\zeta(5)-\frac{13063667}{7620480}+\frac{20293193\pi^2}{6350400}-\frac{107\pi^4}{5040}\right]\notag\\&+\left[\frac{5}{2}\bar r_*^3+\left(\frac{498157}{11760}-\frac{5\pi^2}{4}\right)\bar r_*-\frac{107\pi^2}{84}+5\zeta(3)+\frac{145}{216}\right]W-15\bar r_*V+\frac{1}{15}P(\bar r)\,.
\end{align}
For all coefficients except $c_{20}^{(\pm)}$, the following holds
\begin{equation}
c_{nk}^{(-)}(\bar r_*)=c_{nk}^{(+)}(-\bar r_*)\,,
\label{eq:Cminus_from_Cplus}
\end{equation}
as follows from Eq.~\eqref{eq:down_from_up}, together with the opposite propagation phases entering the two reduced Green's function contributions.
For $c_{20}^{(\pm)}$, instead, we must consider
\begin{equation}
c_{20}^{(-)}(\bar r_*)=c_{20}^{(+)}(-\bar r_*)-\frac{2}{15}P(\bar r)\,,
\label{eq:C20minus}
\end{equation}
to account for the term $\frac{i}{15}P(\bar r)$ in $h_5$, which enters the first and second Green's function contributions with the same sign.

\end{document}